%% file: main.tex
\pdfoutput=1
\newcommand{\sys}{\textsc{ShadowSched}}
\newcommand{\papertitle}{{\sys}: Optimizing LLM Scheduling Continually\\ with In-Production Shadow Simulation}

\newcommand{\company}{\textsc{Bailian}}
\newcommand{\companyfull}{\textsc{Alibaba Bailian}}
\newcommand{\companyintro}{\companyfull{} (\company{} for short)}
\newcommand{\modela}{Qwen-Plus short}
\newcommand{\modelb}{Qwen-Plus long}
\newcommand{\modelc}{Qwen3.8-Flash}
\newcommand{\modeld}{Qwen3.8-Max}
\newcommand{\modelg}{GLM-5}
\newcommand{\modelashort}{Plus short}
\newcommand{\modelbshort}{Plus long}
\newcommand{\modelcshort}{Flash}
\newcommand{\modeldshort}{Max}
\newcommand{\modelabshort}{Plus short, long}
\newenvironment{evalmodeltabular}{\tabularx{\columnwidth}{l>{\centering\arraybackslash}Xll}}{\endtabularx}

\makeatletter
\newcommand{\paperauthors}{%
  \setlength{\affilsep}{0.3em}%
  \renewcommand\Authsep{,\quad}%
  \renewcommand\Authand{,\quad}%
  \renewcommand\Authands{,\quad}%
  \renewcommand\AB@affilsepx{ \quad\protect\Affilfont \, }%
  \author[1]{Jiahao~Wang}%
  \author[1]{Kaixi~Zhang}%
  \author[1]{Shitong~Chen}%
  \author[1]{Xingda~Wei\,{\Envelope}}%
  \author[2]{Sijie~Shen}%
  \author[1]{Jinyu~Gu}%
  \author[2]{Chenguang~Fang}%
  \author[2]{Wenyuan~Yu}%
  \author[1]{Rong~Chen}%
  \affil[1]{\vspace{-2.mm}Institute of Parallel and Distributed Systems, Shanghai Jiao Tong University}%
  \affil[2]{Alibaba Group\vspace{-1.mm}}%
  \date{}}
\makeatother

\newcommand{\paperauthornotes}{%
  \begin{NoHyper}%
  \def\thefootnote{\Envelope}\footnotetext{Xingda Wei is the corresponding author (\url{wxdwfc@sjtu.edu.cn}).}%
  \end{NoHyper}%
  \renewcommand{\thefootnote}{\arabic{footnote}}}

\documentclass[10pt,sigplan,letterpaper,twocolumn]{article}
\usepackage[10pt,nocopyright]{sigmin}

\usepackage{listings}
\usepackage{color}
\usepackage{makecell}
\usepackage[hyphens]{xurl}
\usepackage[breaklinks,colorlinks]{hyperref}
\usepackage[usenames,dvipsnames]{xcolor}
\hypersetup{citecolor=blue,linkcolor=blue}
\usepackage{amsmath,amsopn,amssymb,amsthm}
\usepackage{thmtools}
\usepackage[toc,page]{appendix}
\usepackage{subcaption}
\usepackage{endnotes,microtype,xspace,fancyvrb,multirow}
\usepackage[normalem]{ulem}
\usepackage{booktabs}
\usepackage{csvsimple}
\usepackage{tabularx}
\usepackage{array,underscore,relsize}
\usepackage[T1]{fontenc}
\usepackage{times}
\usepackage{fancyhdr,lastpage}
\usepackage{enumitem}
\usepackage[labelfont=bf,font=normal,skip=1pt]{caption}
\usepackage[export]{adjustbox}
\usepackage{iftex}
\ifXeTeX\else
\usepackage{breakurl}
\fi
\usepackage{pifont}
\usepackage{tablefootnote}
\usepackage{bbding}
\usepackage{algpseudocode}
\usepackage{amssymb}
\usepackage[hang,flushmargin]{footmisc}
\usepackage{textcomp}
\usepackage{graphicx}
\usepackage{float}
\usepackage{authblk}

\usepackage{colortbl}
\definecolor{lightgray}{RGB}{236,236,236}
\definecolor{redcolor}{RGB}{234,51,35}
\definecolor{greencolor}{RGB}{80,177,51}
\definecolor{blackcolor}{RGB}{0,0,0}

\usepackage[compact]{titlesec}
\titleformat*{\section}{\large\bfseries}
\titleformat*{\subsection}{\normalsize\bfseries}
\titleformat*{\subsubsection}{\normalsize\bfseries}
\titlespacing{\section}{0pt}{3ex}{1ex}
\titlespacing{\subsection}{0pt}{2ex}{1ex}

\DeclareCaptionType[fileext=loa]{algorithm}[Algorithm][List of Algorithms]
\definecolor{pcframe}{gray}{0.62}
\definecolor{pcbg}{RGB}{247,248,252}
\definecolor{pcbase}{gray}{0.42}
\definecolor{pcaddbg}{RGB}{255,232,196}
\definecolor{pcadd}{RGB}{214,104,0}
\definecolor{pcdelbg}{RGB}{252,222,222}
\definecolor{pcdel}{RGB}{196,48,48}
\newlength{\pcindent}
\newlength{\pcnumwidth}
\newsavebox{\pcbox}
\newcounter{pcline}
\makeatletter
\newcommand{\pc@line}[6]{%
  \sbox\z@{\hspace*{9pt}\hspace*{#5\pcindent}#6}%
  \ifdim\wd\z@>\linewidth\PackageWarning{pcode}{Line too wide: \the\wd\z@}\fi
  \par\noindent
  \llap{\makebox[\pcnumwidth][r]{\scriptsize #3}\hspace{4pt}}%
  \colorbox{#1}{\makebox[\linewidth][l]{%
    \rlap{\color{#2}\rule[-0.3\baselineskip]{1.6pt}{\baselineskip}}%
    \rule[-0.3\baselineskip]{0pt}{\baselineskip}%
    \hspace*{5pt}\hspace*{#5\pcindent}{\color{#4}#6}\hspace*{4pt}}}\par}
\newcommand{\pcl}[2][0]{\stepcounter{pcline}%
  \pc@line{pcbg}{pcbg}{\color{black!40}\arabic{pcline}}{pcbase}{#1}{#2}}
\newcommand{\pca}[2][0]{\stepcounter{pcline}%
  \pc@line{pcaddbg}{pcadd}{\color{pcadd}\bfseries\arabic{pcline}}{black}{#1}{#2}}
\newcommand{\pcd}[2][0]{%
  \pc@line{pcdelbg}{pcdel}{\color{pcdel}\bfseries\textminus}{black!55}{#1}{#2}}
\newcommand{\pckw}[1]{\textbf{#1}}
\newcommand{\pcfn}[1]{\mbox{\textsc{#1}}}
\newcommand{\pccm}[1]{{\color{black!50}$\triangleright$~#1}}
\newcommand{\pctag}[1]{\hfill{\sffamily\bfseries\color{pcadd}(#1)}}
\newcommand{\pcaddkey}{{\setlength{\fboxsep}{0pt}\colorbox{pcaddbg}{%
  \color{pcadd}\rule[-0.2ex]{1.6pt}{1.6ex}\hspace{0.9em}}}}

\newenvironment{pcode}{%
  \setcounter{pcline}{0}%
  \begin{lrbox}{\pcbox}%
  \begin{minipage}{\dimexpr\linewidth-\pcnumwidth-4pt-0.8pt\relax}%
  \fontsize{8}{10.4}\selectfont\setlength{\fboxsep}{0pt}%
  \setlength{\parskip}{0pt}\setlength{\parindent}{0pt}%
  \pc@gap}{%
  \pc@gap\end{minipage}\end{lrbox}%
  \par\noindent\hspace*{\dimexpr\pcnumwidth+4pt\relax}%
  {\setlength{\fboxsep}{0pt}\setlength{\fboxrule}{0.4pt}%
  \fcolorbox{pcframe}{pcbg}{\usebox{\pcbox}}}\par}
\newcommand{\pc@gap}{\par\noindent{\color{pcbg}\rule{\linewidth}{2.5pt}}\par}
\makeatother

\hypersetup{
  colorlinks,
  linkcolor={red!50!black},
  citecolor={blue!50!black},
  urlcolor={blue!80!black}
}

\newlength{\halfwidth}
\AtBeginDocument{\setlength{\halfwidth}{\columnwidth}}

\newcommand{\fig}[1]{Figure{~\ref{#1}}}
\newcommand{\alg}[1]{Algorithm{~\ref{#1}}}
\newcommand{\eg}{e.g.,~}

  \newcommand{\appref}[1]{Appendix~\ref{#1}}

  \newcommand{\mainref}[1]{\ref{#1}}
\newcommand{\mainfig}[1]{Figure{~\mainref{#1}}}

\newcommand{\stitle}[1]{\vspace{1.1ex}\noindent{\bf #1}}
\newcommand{\nospacestitle}[1]{\noindent{\bf #1}}
\newcommand{\etitle}[1]{\vspace{0.5ex}\noindent{\em \ul{#1}}}

\usepackage{tikz}

\usepackage{flushend}
\usepackage{soul}

\begin{document}
\raggedbottom

\title{\Large \bf{\papertitle}}

\paperauthors

\maketitle

\paperauthornotes

\input{abs}

\input{body/intro.tex}

\input{body/bg-v1.tex}

\input{body/overview.tex}

\input{body/design.tex}

\input{body/eval.tex}

\input{body/related.tex}

\input{body/concl.tex}

\small{
\bibliographystyle{plain}
\bibliography{paper}
}

\flushcolsend
\clearpage
\raggedcolsend
\raggedend
\appendix
\input{body/appendix.tex}

\end{document}

%% file: abs.tex
\begin{abstract}
\noindent
This paper provides the first large-scale characterization of deployed intra-cluster LLM
request scheduling policies at {\companyfull}, one of the world's largest model-as-a-service
(MaaS) providers.
We find a missing requirement for policy development: each cluster's policy must
 be customized and validated continually, at production scale.
However, manual policy development is slow and small-scale testbeds cannot faithfully
reproduce online performance, so policy updates lag behind in production.

We present {\sys}, a framework that continually develops per-cluster policies on
full-scale, CPU-based simulated clusters using autotuning and addresses two challenges.
First, simulation-only validation is unreliable, as deviations from production can lead
to policies that degrade online serving.
{\sys} validates policies via \emph{in-production shadow simulation}, replicating online
gateway requests to simulated clusters to check fidelity against production and compare
candidates.
This is practical because LLM requests are GPU-heavy, so off-path CPU simulation costs
little.
To evaluate many policies and hyperparameters without gateway overhead, {\sys}
runs offline search on recorded traces and shadow-simulates only the top-$K$
candidates online.
Second, frequent model, hardware, and inference engine changes require rapid simulator
iteration with cluster-wide fidelity, and offline search needs fast simulation.
We build a modular, fast cluster simulator that models cluster-wide control flow and
localizes errors per module, so coding agents can recalibrate it and {\sys} can autotune
policies (\eg 52~CPU-minutes offline plus 6~hours online), each within a day.

{\sys} has been deployed at {\company} for one month across multiple thousand-GPU clusters
serving models of up to 2.4\,T parameters.
Over multi-day runs, its shadow simulation matches online mean latencies within 8\% error,
and {\sys} finds policies that outperform human-tuned ones (\eg reducing mean and P90
latencies by 13\% and 27\%); the new policies are now rolled out to similar clusters.
\end{abstract}

%% file: body/intro.tex
\section{Introduction}
\label{sec:intro}

\noindent
Intra-cluster LLM request scheduling selects a serving instance for each
request and is critical to serving latency and cluster utilization.
Recent work has proposed many policies that balance key-value cache (KVCache)
reuse, load balance, and service-level objective (SLO)
attainment~\cite{sun2024llumnix,qin2025mooncake,srivatsa2025preble,zhang2026lmetric,wang2026smetric,zhu2025polyserve,chen2025slosserve}.
However, by characterizing the policies deployed at {\companyintro}, one of the world's
largest model-as-a-service (MaaS) providers with over 100{,}000 GPUs in total, across
about 2{,}000 clusters cumulatively over 16 weeks (\textsection{\ref{sec:motiv}}),
we found a problem left unaddressed:
\emph{each cluster's policy must be customized and validated continually, at production
scale}.

\stitle{Characterization: No single policy fits changing serving conditions.\,}
First, which policy and hyperparameters perform best depends on the
\emph{serving conditions}, such as cluster scale, request load, SLOs, model, and
inference engine.
Existing policies combine different per-instance scheduling indicators via
diverse filtering and scoring methods,
using hyperparameters to trade off conflicting goals (\textsection{\ref{sec:bg}}), yet
serving conditions shift these tradeoffs.
For example, when a model's KVCache is small, instances can fetch cached prefixes
quickly from a global KVCache store~\cite{qin2025mooncake}, so policies that favor
load balance over local KVCache reuse perform better.
We analyzed how the best policy shifts with conditions in our experiments;
more importantly, our findings are consistent with our characterization:
clusters supporting seven applications with diverse serving conditions
deploy
four distinct policies with 44 hyperparameter configurations, and none
dominates (\textsection{\ref{sec:motiv}}).

Second, serving conditions change frequently in the wild: across {\company}'s platform,
the median interval between changes within a cluster (\eg engine updates, model
upgrades, and cluster rescaling) is 6.1~days (\textsection{\ref{sec:motiv}}).
A platform must therefore customize deployed policies frequently.
In our characterization, we have also observed that, over the 16 weeks, 27 engineers
made 443 policy changes on 276 clusters, a median of 22 per week and up to 14 on a
single cluster in 24~hours, to adapt to changing conditions, fix anomalies, or roll out
new policies (\textsection{\ref{sec:motiv}}).

\stitle{Limitations of current practice.\,}
Changing conditions require continual per-cluster policy customization, yet engineers
lack a fast, accurate, and safe way to develop and evaluate policies at production scale.
To develop a policy, they typically collect an offline trace, replay a scaled-down
version on a small testbed to evaluate the policy, and inspect the logs to iteratively
refine it.
This process has two problems.
First, development typically takes days to weeks to ablate indicators, filtering and
scoring, and hyperparameters, which cannot always keep pace with condition changes.
Second, validating a policy offline on a small-scale cluster cannot faithfully reproduce
online performance.
This is because (1)
cluster scale affects policy selection: on 32 instances, weights tuned for 32 sustain
43\% higher load than weights tuned for 4,
and we have also observed scale-related tuning in production (\textsection{\ref{sec:motiv}});
and (2) offline traces can differ from the online workload.
Duplicating a full-scale GPU cluster is impractical, and direct in-production
evaluation is risky even with canary releases.

Because policy development is slow and validation is hard, engineers often keep a
proven policy as serving conditions change and retune only when time permits or an
anomaly is reported, so policy updates lag behind condition changes (a median of 22
policy changes vs.\ 72 condition changes per week; \textsection{\ref{sec:motiv}}),
and this lag can even cause serving anomalies.
This also explains why, as engineers told us, they suspect many deployed
clusters still have room for
improvement, which we confirmed in Case~1 in \textsection{\ref{sec:eval}}.

\stitle{Our approach.\,}
We present {\sys}, a framework that automates policy search and validation to customize
each cluster's scheduling policy quickly and accurately.
{\sys} develops candidate policies on full-scale, CPU-based simulated clusters instead of
testing them on small-scale GPU testbeds or tuning directly in production.
By default, {\sys} autotunes existing policies and their hyperparameters so updates
can be hot-patched onto running clusters, and we also explored using coding agents to
evolve router code into new policies (\textsection{\ref{sec:eval-improve}}).
Though this approach is intuitive,
its \textbf{first challenge} is validating policies reliably:
if the simulator or simulated conditions
deviate from production, a policy that performs well in simulation can still
degrade online serving.

We address this challenge with \textbf{in-production shadow simulation}
(\textsection{\ref{sec:overview}}), which validates the effectiveness of policies
with the same requests as online serving in production.
At the cluster gateway, we replicate incoming requests to full-scale simulated clusters
that run alongside the production GPU cluster: one runs the deployed policy, and the
others run candidates.
We check simulation fidelity in real time by comparing the deployed policy's simulated
performance against production measurements.
When this check passes, we recommend a candidate only if it outperforms the deployed
policy in simulation under the same requests and arrival times.
Running at full scale with online requests avoids both scale and offline--online workload
mismatches.
Moreover, because the policy is orthogonal to how we simulate the cluster, matching
production on the deployed policy confirms fidelity for candidates as well.

Online full-scale simulation is practical for LLM serving because it costs little and
barely affects serving:
(1) online serving already logs the deployed policy's latencies, providing full-scale
ground truth with no extra GPUs or profiling;
(2) because LLM requests are GPU-heavy, replacing GPU execution with fast CPU
predictions uses under 2\% as many vCPUs as the GPU hosts; and
(3) shadow simulations run off the critical path, and gateway replication to a
few simulated clusters adds negligible delay relative to LLM inference.

While shadow simulation reliably evaluates a few candidates, developing an effective
policy requires evaluating many policies and hyperparameters, and replicating online
requests to so many simulated clusters would incur gateway overhead.
{\sys} thus uses a \textbf{two-step offline--online process}
(\textsection{\ref{sec:overview}}): it runs offline search on recorded production traces
faster than real time, bypassing the gateway, and shadow-simulates only the top-$K$
candidates online.
Online validation is still necessary because simulators calibrated offline can overfit
recorded traces and the online workload may change.

To make {\sys} work,
a \textbf{second challenge} is building and maintaining
a cluster simulator that meets three requirements:
(1)~cluster-wide fidelity beyond a single serving instance to pass the online check and
rank policies accurately;
(2)~rapid adaptation to cluster updates as models, hardware, and especially inference engines change frequently; and
(3)~fast full-scale replay so offline search can explore many candidates within a limited
time and CPU budget.
Existing LLM inference
simulators~\cite{agrawal2024vidur,patel2024splitwise,cho2025llmservingsim2,feng2026frontier}
do not meet all three, and doing so is
usually considered costly.

Compared with a state-of-the-art simulator, Frontier~\cite{feng2026frontier}, our cluster
simulator (\textsection{\ref{sec:design}}) is more accurate and
$36\times$ faster, and recalibrates within a day with minimal GPU profiling,
through the following techniques.
First, we model cluster-wide control flow: router indicator tracking, global
KVCache-store behavior, and instance CPU logic.
These steps take little time, but omitting them alters routing and GPU batching,
hurting cluster-level fidelity.
Second, the simulator must be recalibrated after each change;
manual calibration is labor-intensive, while naively using coding agents can overfit traces
and still requires costly GPU profiling.
We therefore (1)~localize errors per module against production logs and (2)~extract
exact kernel-level GPU execution graphs for simpler per-kernel predictors, letting
agents recalibrate within a day, well inside the 6.1-day median interval between
condition changes.
Third, we optimize predictors and prefix matching in Rust while preserving fidelity,
letting {\sys} autotune a policy within a day (\eg 52~CPU-minutes of offline search
plus 6-hour online validation, vs.\ days to weeks of manual development).

\stitle{Deployment results (\textsection{\ref{sec:eval}}).\,}
{\sys} has run in production at {\company} for one month across four representative
prefill-only clusters (three at thousand-GPU scale) and multiple similar-scale counterpart
clusters, which serve mixture-of-experts (MoE) models of up to 2.4\,T parameters.
Over 7--12 days per representative cluster, the production dashboard shows shadow
simulation reproduces online performance, with under 8\% peak-window error
in mean time to first token (TTFT).
The simulator stayed accurate without modification until an engine update, after which
we restored its accuracy within a day.
Finally, {\sys} found better policies for all three thousand-GPU representative clusters
(one retired before rollout).
On one, a canary release reduced mean and P90 TTFT by 13\% and 27\%, closely matching
shadow simulation's prediction, and the simulator remained accurate under the new policy.
On the other, the policy rolled out alongside an engine upgrade, and
ablating it in simulation shows about 9\% lower mean and P90 TTFT from the policy
alone.
Both policies have been deployed to all counterpart clusters serving the same models with
similar scale and SLOs.

%% file: body/bg-v1.tex
\section{Background: LLM Request Scheduling}
\label{sec:bg}

\begin{figure}[t]
    \begin{minipage}{\linewidth}
    \centering
    \begin{tikzpicture}
        \node[anchor=south west, inner sep=0] (architecture) at (0,0)
            {\includegraphics[width=0.9\linewidth,trim={0bp 11.5bp 0bp 7bp},clip]{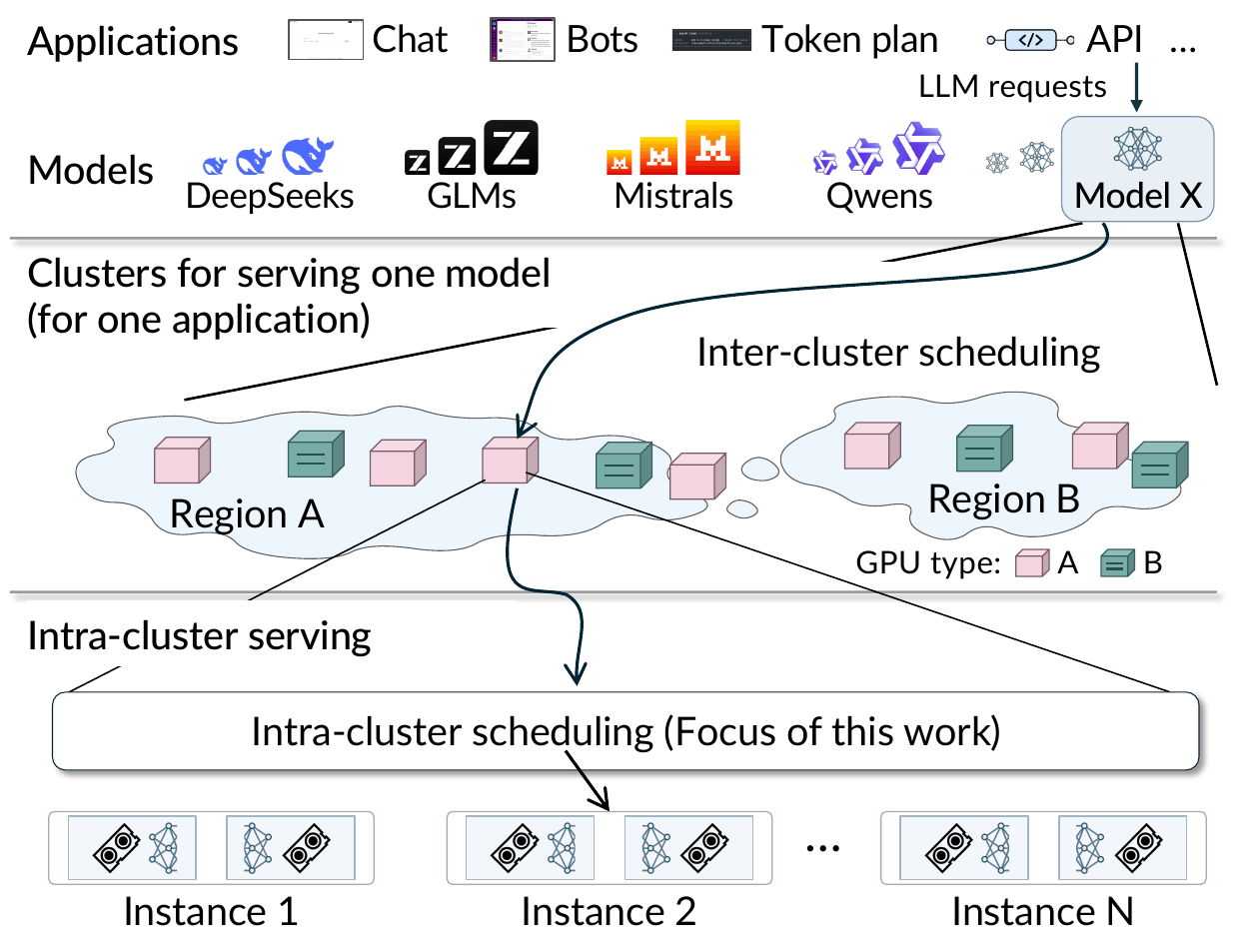}};
        \begin{scope}[x={(architecture.south east)}, y={(architecture.north west)}]
            \node[anchor=base east, inner sep=0, font=\footnotesize] at (0.551,0.61383) {\ding{182}};
            \node[anchor=base east, inner sep=0, font=\footnotesize] at (0.194,0.19749) {\ding{183}};
        \end{scope}
    \end{tikzpicture}
    \end{minipage} \\[1pt]
    \begin{minipage}{\linewidth}
    {\color{black!25}\hrule height 0.3pt}
    \captionsetup{position=bottom,skip=1.5pt}
    \caption{\small{%
    Large-scale LLM serving architecture.
    }}
    \label{fig:llm-service-architecture}
    \end{minipage}
    \par\vspace{-10pt}
\end{figure}

\nospacestitle{Large-scale LLM serving ({\fig{fig:llm-service-architecture}}).\,}
MaaS providers serve diverse
\emph{applications}~\cite{xiang2026servegen,qin2025mooncake}, each using models from
multiple families and sizes.
Because applications have distinct
SLOs~\cite{zhong2024distserve,patel2024splitwise,sun2024llumnix,xiang2026servegen} and
workload characteristics, such as KVCache
reuse~\cite{wang2025kvcachewild,qin2025mooncake,zheng2024sglang}, deploying them
requires different hardware configurations and parallelism
strategies~\cite{zhong2024distserve}.
To simplify deployment, providers thus dedicate logical serving \emph{clusters} (which can
share a datacenter), each exclusively serving one application and one model.
An application may need multiple clusters for serving due to
geo-affinity or coping with cases with insufficient GPUs within a cluster~\cite{mao2025skyserve,raichura2026bedrock}.

Each cluster contains a \emph{gateway}, which receives incoming requests, and
multiple serving \emph{instances}.
Each instance comprises a group of GPUs that jointly execute LLM inference, typically by
partitioning a copy of the model parameters across
them~\cite{zhong2024distserve,li2023alpaserve,zhu2025megascaleinfer,deepseek2024v3}.
An \emph{inference engine} (we may use \emph{engine} for short) implements each instance.

Serving an LLM request has two phases: \emph{prefill} processes input tokens to
produce the first output token and populate KVCache, after which \emph{decode}
generates subsequent tokens one by one while updating KVCache.
Both phases can run on the same instance (\emph{PD-colocated} serving).
Alternatively, because their resource demands differ, they can run on
separate instances (\emph{PD-disaggregated} serving) with KVCache transferred from the
prefill to the decode
instance~\cite{zhong2024distserve,qin2025mooncake,patel2024splitwise}.
As is common in production, our deployments place these instances in
separate \emph{prefill-only} and \emph{decode-only} clusters.

This hierarchy leads to two levels of request scheduling:

\stitle{\ding{182} Inter-cluster request scheduling.\,}
It routes each request to a cluster serving its application and
model based on cluster-level indicators, \eg spare capacity, user
distance, and KVCache or session affinity~\cite{raichura2026bedrock,balseiro2026dlb}.
While this paper focuses on intra-cluster scheduling, {\sys} can naturally extend to
inter-cluster policy tuning by placing an inter-cluster router over multiple simulated
clusters; we leave this to future work.

\stitle{\ding{183} Intra-cluster request scheduling (focus of this work).\,}
A cluster's gateway forwards each request to a \emph{router}, which selects an
instance for execution~\cite{sun2024llumnix,qin2025mooncake,raichura2026bedrock}.
Common scheduling goals include:
(1) \emph{load balance} across
instances~\cite{sun2024llumnix,jain2024intelligentrouter};
(2) \emph{KVCache reuse}, routing requests to instances with locally cached
prefixes~\cite{zheng2024sglang,qin2025mooncake,wang2025kvcachewild,zhang2026lmetric};
(3) \emph{SLO attainment}, increasing the fraction of requests meeting latency SLOs
such as TTFT and time per output token
(TPOT)~\cite{jain2024intelligentrouter,zhu2025polyserve,chen2025slosserve}; and
(4) \emph{interference avoidance}, separating short and long requests (\eg via
length bucketing)~\cite{stojkovic2025dynamollm,she2026laps}.

To achieve these goals, mainstream policies compose two primitives: a \emph{filter}
that excludes unsuitable (\eg overloaded)
instances~\cite{srivatsa2025preble,shan2025aibrix,wang2026smetric} and a \emph{score}
that ranks the rest (\eg by load and KVCache reuse) to select the top-ranked
one~\cite{llmd2025,zhang2026lmetric}.
Both primitives use per-instance \emph{scheduling indicators} as input, such as
instance load, reusable KVCache, and session
affinity~\cite{llmd2025,wang2026smetric}.
Policies differ in which indicators they use and how they combine them---\eg via
weighted sums~\cite{vllm-code,shan2025aibrix,llmd2025},
multiplication~\cite{zhang2026lmetric}, or analytical latency
models~\cite{qin2025mooncake,zhu2025polyserve}.
Most policies also expose \emph{hyperparameters} (\eg filter thresholds and
scoring weights) to control the tradeoffs.

\section{Diverse and Changing Policies for LLM Scheduling in the Wild}
\label{sec:motiv}

\nospacestitle{Characterizing LLM scheduling in the wild.\,}
To study how LLM scheduling policies are deployed and updated at scale, we collected
operational data and scheduling configurations on {\company}'s MaaS platform (covering
over 100{,}000 GPUs) for more than 16 weeks, cumulatively spanning about 2{,}000 clusters.
For each cluster, we collected:
(1) the application it serves (\eg a coding agent or customer-service chatbot);
(2) daily serving performance, including TTFT; and
(3) the deployed scheduling policy (its scheduling indicators, how it combines them, and
its hyperparameters), which engineers may update every few hours or days.

\begin{table}[t]
\centering
\small
\captionsetup{skip=3pt}
\vspace{6pt}
\caption{Diverse scheduling policies in selected production clusters from two applications
(full table in \appref{sec:production-configurations}).
$P_1$--$P_4$ denote different policies; $w_1$--$w_4$ are their weights
for KVCache preference, load, prefill tokens,
and prefill batch size, respectively.
Size is instance count relative to each application's largest cluster.
}
\label{tab:prod-routing-configurations}
\setlength{\tabcolsep}{1.8pt}
\renewcommand{\arraystretch}{1.0}
\setlength{\aboverulesep}{0.3ex}
\setlength{\belowrulesep}{0.4ex}
\newlength{\clustersizewidth}
\setlength{\clustersizewidth}{3em}
\newcommand{\clustersizebar}[1]{%
    \makebox[\clustersizewidth][l]{%
        \textcolor{black!55}{\rule{#1\clustersizewidth}{0.7ex}}}}
\input{data/prod-routing-configurations}
\begin{tabular*}{\columnwidth}{@{\extracolsep{\fill}}l l c l c@{}}
\toprule
App & Policy & Cluster & \multicolumn{1}{c}{Size} & Weights \\
\midrule
\routingconfigurationrows
\bottomrule
\end{tabular*}
\par\vspace{-4pt}
\end{table}

\stitle{Observation 1. Diverse LLM scheduling policies deployed.\,}
Across a production snapshot of 454 clusters in seven applications
(Table~\ref{tab:prod-routing-configurations} and
\appref{sec:production-configurations}), deployed policies vary widely:
(1) Clusters deploy different policies ($P_1$--$P_4$), even within the same
application (\eg Chatbot1 uses $P_1$--$P_3$).
While {\company} mainly scores instances via weighted sums, $P_1$--$P_4$
combine different subsets of four scheduling indicators (\mbox{$w_1$--$w_4$}).
(2) Even under the same policy, clusters set different weights across and
within applications (\eg the $P_2$ clusters in Chatbot1 and Agent1).
(3) No single policy or configuration (a policy with specific weights)
dominates: the 454 clusters use 44 distinct configurations, and the most widely deployed
policy ($P_1$) and configuration account for 40.5\% and 20.1\% of surveyed instances.

We attribute this diversity to differences in serving conditions across
clusters, which we examine empirically below.
Following how engineers typically evaluate policies during development (and in prior
studies~\cite{zhang2026lmetric,DBLP:conf/asplos/MiaoSDXL0J24,DBLP:journals/pvldb/AliPYS22,DBLP:conf/osdi/GujaratiKAHKVM20}),
we replay scaled-down production traces on a small testbed of up to 32 prefill-only
instances (one GPU each), using an MoE model unless otherwise noted.
We compare {\company}'s policy (with default or tuned weights) against recent
open-source baselines: llm-d~\cite{llmd2025} with load balance only and with
its default policy,
Dynamo~\cite{ai-Dynamo}, LMetric~\cite{zhang2026lmetric},
Preble~\cite{srivatsa2025preble}, and SMetric~\cite{wang2026smetric}.
We evaluate the prefill-only setting here, leaving the detailed setup and the same
experiments in the PD-colocated setting to \appref{sec:motivation-setup}.

\begin{figure}[t]
\centering
\includegraphics{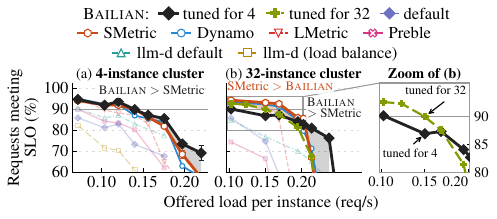}
\par
\includegraphics{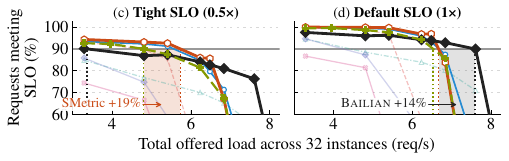}
\captionsetup{belowskip=-9pt}
\caption{\small{%
SLO attainment on an agent workload for different policies:
(a, b)~under different scales (4 vs.\ 32 prefill-only instances) with the tight SLO; and
(c, d)~under different SLOs on 32 instances.
}}
\label{fig:routing-scale-and-slo}
\end{figure}

\etitle{Cause \#1: A better policy is scale- and load-dependent.\,}
In {\fig{fig:routing-scale-and-slo}\,(a, b)}, we sweep per-instance offered load for an
internal agent workload on 4 and 32 instances.
Following {\company} and prior work~\cite{wang2026smetric}, we set the SLO bound as a
linear function of input length.
On 4 instances (a), {\company}'s policy tuned for 4 instances matches or surpasses all
baselines.
On 32 instances (b), however, the best policy shifts with both scale and load: at low
request load, SMetric (followed by Dynamo) achieves the highest SLO attainment, 2--5\%
higher than {\company} (tuned for 32); at high request load, SMetric and Dynamo drop due
to trading KVCache hits for load balance, while {\company}'s KVCache-heavy weights (tuned
for 4) degrade more slowly.
Besides policies, the best weights for a policy also change:
on 32 instances, {\company} (tuned for 32)
sustains 43\% higher load at 90\% SLO attainment than weights tuned for 4 (Zoom of (b)).

\etitle{Cause \#2: A better policy is SLO-dependent.\,}
{\fig{fig:routing-scale-and-slo}\,(c, d)} further repeats the 32-instance experiment under the
default SLO and a tight SLO (as in (a, b), half the default TTFT bound).
Under the tight SLO (c), SMetric sustains the highest request load at 90\% SLO
attainment, 19\% higher than {\company} (tuned for 32).
Under the default SLO (d), the order reverses: {\company}'s policy becomes best,
sustaining 14\% higher request load than SMetric.
A tight SLO requires routing away from busy instances to avoid queuing (favoring
SMetric), whereas a looser SLO tolerates queuing, allowing {\company}'s policy to keep
requests on prefix-cached instances, save prefill computation, and sustain higher load.

\begin{figure}[t]
\centering
\includegraphics{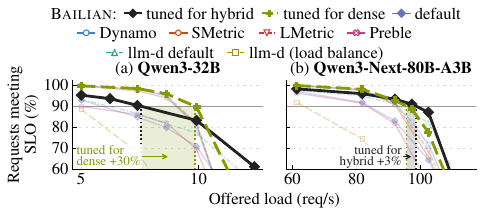}
\captionsetup{belowskip=-9pt}
\caption{\small{%
SLO attainment of scheduling policies under different models: Qwen3-32B (dense)
and Qwen3-Next-80B-A3B (hybrid) on 8 prefill-only instances replaying a chatbot trace.
}}
\label{fig:routing-policy-cost-by-model}
\end{figure}

\etitle{Cause \#3: A better policy is model- and engine-dependent.\,}
{\fig{fig:routing-policy-cost-by-model}} displays the results
of replaying an internal chatbot trace on 8 instances of a
dense model (Qwen3-32B) and a hybrid linear-attention MoE model (Qwen3-Next-80B-A3B).
On the dense model (a), {\company} (tuned for dense) sustains the highest request load at
90\% SLO attainment, 30\% higher than {\company} (tuned for hybrid).
On the hybrid model (b), the order reverses: {\company} (tuned for hybrid) becomes best,
sustaining 3\% higher request load than {\company} (tuned for dense).
{\company} (tuned for hybrid) weights prefix matches more heavily, trading load balance
for KVCache reuse.
It underperforms on the dense model because prefill is $10\times$ slower, so
queuing exceeds the SLO's fixed budget.
Note that these observations also apply across engines for one model, \eg when optimized
operators or parallelism changes reduce prefill cost
(\textsection{\ref{sec:design-adaptation}}, \textsection{\ref{sec:eval-improve}}).

\begin{figure}[t]
\centering
\includegraphics[trim={0bp 0.25bp 0bp 0bp},clip]{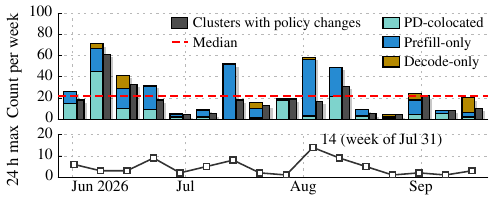}
\captionsetup{belowskip=-7pt}
\caption{\small{%
Cluster-level scheduling policy changes over 16 weeks.
(Top) Changes per week stacked by cluster type, paired with dark gray bars showing the
number of clusters changed each week; the red dashed line marks the weekly median (22).
(Bottom) The most changes made to a single cluster within 24 hours in each week.
}}
\label{fig:prod-routing-weight-changes-per-week}
\end{figure}

\stitle{Observation 2. Scheduling policies change over time for changing serving
conditions, anomaly fixes, and new rollouts.\,}
To study how deployed policies evolve, we analyzed scheduling configuration logs over
16 consecutive weeks covering all instances on {\company}'s MaaS platform
({\fig{fig:prod-routing-weight-changes-per-week}}).
Each logged event switches between policies ($P_1$--$P_4$, by enabling or disabling
weights among $w_1$--$w_4$ in Table~\ref{tab:prod-routing-configurations}) or retunes
their values; we count both as changes.
We can see that, over the 16 weeks, 27 engineers made 443 changes across 276 clusters,
with changes every week (median 22 per week).
Most changes (89\%) occurred on prefill-only and PD-colocated clusters, where routers
must balance KVCache reuse against load.
Changes can also be frequent within a single cluster (up to 14 within 24 hours).

By analyzing available changelogs and discussing with engineers, we attribute these
changes to changing serving conditions and two other operational causes:

\begin{figure}[t]
\centering
\includegraphics[width=\columnwidth]{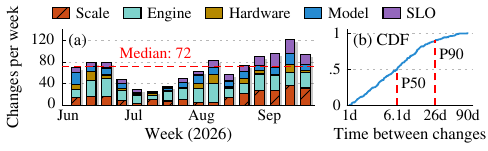}
\captionsetup{belowskip=-7pt}
\caption{\small{%
Serving condition changes in production over 16 weeks.
(a) Weekly counts by type; a change that affects two types counts in both.
(b) Time between consecutive changes within a cluster, including changes
rolled out on a new cluster for major updates.
}}
\label{fig:serving-condition-change-frequency}
\end{figure}

\etitle{Cause \#1: On-demand tuning as serving conditions change.\,}
As shown in Observation~1, serving conditions (\eg cluster scale) can affect which
policy is better.
{\fig{fig:serving-condition-change-frequency}} shows that serving conditions changed
frequently over 16 consecutive weeks (median 72 per week, categorized by type in (a)),
with a median of 6.1 days between changes in (b).
For scale, we only count changes of at least 30\% in a cluster's daily minimum instance
count.
Because SLO changes are not logged, we infer them in (a) when a cluster's two-day mean
TTFT changes by over 50\%.

\begin{figure}[t]
\centering
\includegraphics[trim={0bp 0.25bp 0bp 0bp},clip]{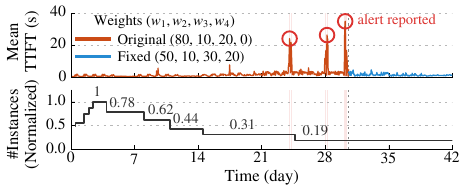}
\captionsetup{belowskip=-9pt}
\caption{\small{%
{\modelg}, a prefill-only cluster, during gradual scale-down.
(Top) 30-minute mean TTFT before and after updating policy weights.
(Bottom) Cluster scale, normalized to the peak.
}}
\label{fig:prod-glm-scale-down}
\end{figure}

Although each change may require policy retuning, engineers often lack the time to do so
for every change and instead keep the existing policy and weights until performance
degrades.
{\fig{fig:prod-glm-scale-down}} shows such a case on {\modelg}, a prefill-only cluster.
As traffic shifted to a newly released version of the model, engineers gradually scaled
down this cluster while keeping its original policy weights $(80, 10, 20, 0)$.
The cluster ran normally for the first 23 days.
From day~24, with its scale at or below $0.31\times$ the peak, TTFT spiked three times,
triggering an alert on day~30.
Engineers stepped in and found that because the original weights favored KVCache reuse
($w_1=80$), requests sharing cached prefixes concentrated on a subset of instances and
caused severe load imbalance at smaller scales.
They then lowered the KVCache weight and raised the prefill-load weights (\emph{Fixed}),
and mean TTFT returned to normal.

\begin{figure}[t]
\centering
\includegraphics{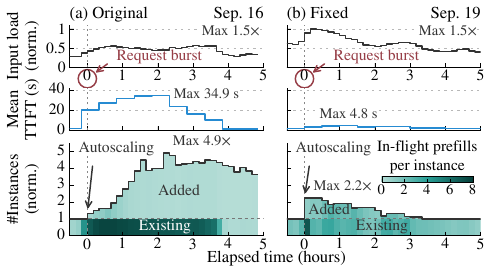}
\captionsetup{belowskip=-8pt}
\caption{\small{%
(a) Original policy and (b) fixed policy during request bursts with autoscaling.
(Top) Input load normalized to the peak across both events.
(Middle) 30-minute mean TTFT.
(Bottom) Normalized instance count (existing $\le 1$, added $>1$), colored by average
in-flight prefills per instance.
}}
\label{fig:prod-glm-scaleout-routing}
\end{figure}

\etitle{Cause \#2: Addressing scheduling anomalies.\,}
Under specific workloads, a deployed policy can exhibit scheduling anomalies that
require fixes.
{\fig{fig:prod-glm-scaleout-routing}}\,(a) shows such an anomaly during a request burst:
although autoscaling scaled the cluster to $4.9\times$ its initial size (bottom), mean
TTFT still spiked (middle).
Engineers stepped in and found that the newly added instances ran far fewer in-flight
prefills than the existing ones (shading, bottom).
The reason was that requests in the burst had high KVCache reuse: because added
instances held no KVCache and the policy used a loose filter for overloaded instances,
the router kept sending requests to existing instances holding KVCache even after they
became overloaded.
Engineers fixed this by tightening the overload filter, so that the router excludes
overloaded instances before scoring the rest.
During a larger burst on a later day ({\fig{fig:prod-glm-scaleout-routing}}\,(b)),
requests were distributed evenly across instances, keeping TTFT low.

\etitle{Cause \#3: Introducing or adopting new policies.\,}
Engineers also update clusters to roll out newly developed policies (\eg
incorporating new scheduling indicators) or adopt policies shown effective in the
literature.

%% file: data/prod-routing-configurations.tex
\newcommand{\routingconfigurationrows}{%
\multirow[t]{4}{*}{Chatbot1} & \multirow{2}{*}{$P_{1}: (w_1,w_2)$} & C1 & \clustersizebar{0.625} & $(10,20)$ \\
 &  & C2 & \clustersizebar{0.125} & $(10,50)$ \\
\cmidrule(l){2-5}
 & \multirow{1}{*}{$P_{2}: (w_1,w_2,w_3)$} & C3 & \clustersizebar{1} & $(10,10,50)$ \\
\cmidrule(l){2-5}
 & \multirow{1}{*}{$P_{3}: (w_1,w_2,w_4)$} & C4 & \clustersizebar{0.125} & $(50,25,30)$ \\
\midrule
\multirow[t]{4}{*}{Agent1} & \multirow{2}{*}{$P_{2}: (w_1,w_2,w_3)$} & C1 & \clustersizebar{1} & $(80,10,20)$ \\
 &  & C2 & \clustersizebar{0.34} & $(80,10,30)$ \\
\cmidrule(l){2-5}
 & \multirow{2}{*}{$P_{4}: (w_1,w_2,w_3,w_4)$} & C3 & \clustersizebar{0.48} & $(30,0,20,30)$ \\
 &  & C4 & \clustersizebar{0.46} & $(50,10,30,20)$ \\
}

%% file: body/overview.tex
\section{Scheduling Policy Development with In-Production Shadow Simulation}
\label{sec:overview}

\nospacestitle{Continual policy development.\,}
{\sys} develops intra-cluster scheduling policies for each serving cluster by
combining offline policy search with in-production shadow simulation on full-scale,
CPU-based simulated clusters.
We first use offline search to explore candidate policies on traces of past production
requests recorded at the cluster's gateway.
We then use
shadow simulation to validate promising candidates on incoming requests replicated at
the same gateway alongside the production GPU cluster.
During validation, we also check simulation fidelity against the deployed policy's
production measurements before recommending a candidate.

We start a policy development iteration when deploying a new cluster and repeat it
when the cluster's serving conditions (\eg workload, inference engine, cluster scale,
model, hardware, parallelism, or SLOs) change.
By default, {\sys} takes a set of candidate policies (\eg provided by engineers) and
searches over these policies and their hyperparameters.
{\sys} can also use coding agents to develop new
policies~\cite{novikov2025alphaevolve,lin2026atumai}, \eg by iteratively
evolving the router code to improve the simulated latencies.
Our initial exploration shows positive results (Case~4 in \textsection{\ref{sec:eval-improve}}); we leave a systematic
study to future work.

\begin{figure}[t]
    \begin{minipage}{\linewidth}
    \centering
    \includegraphics[width=0.98\linewidth,trim={252bp 504bp 241bp 172bp},clip]{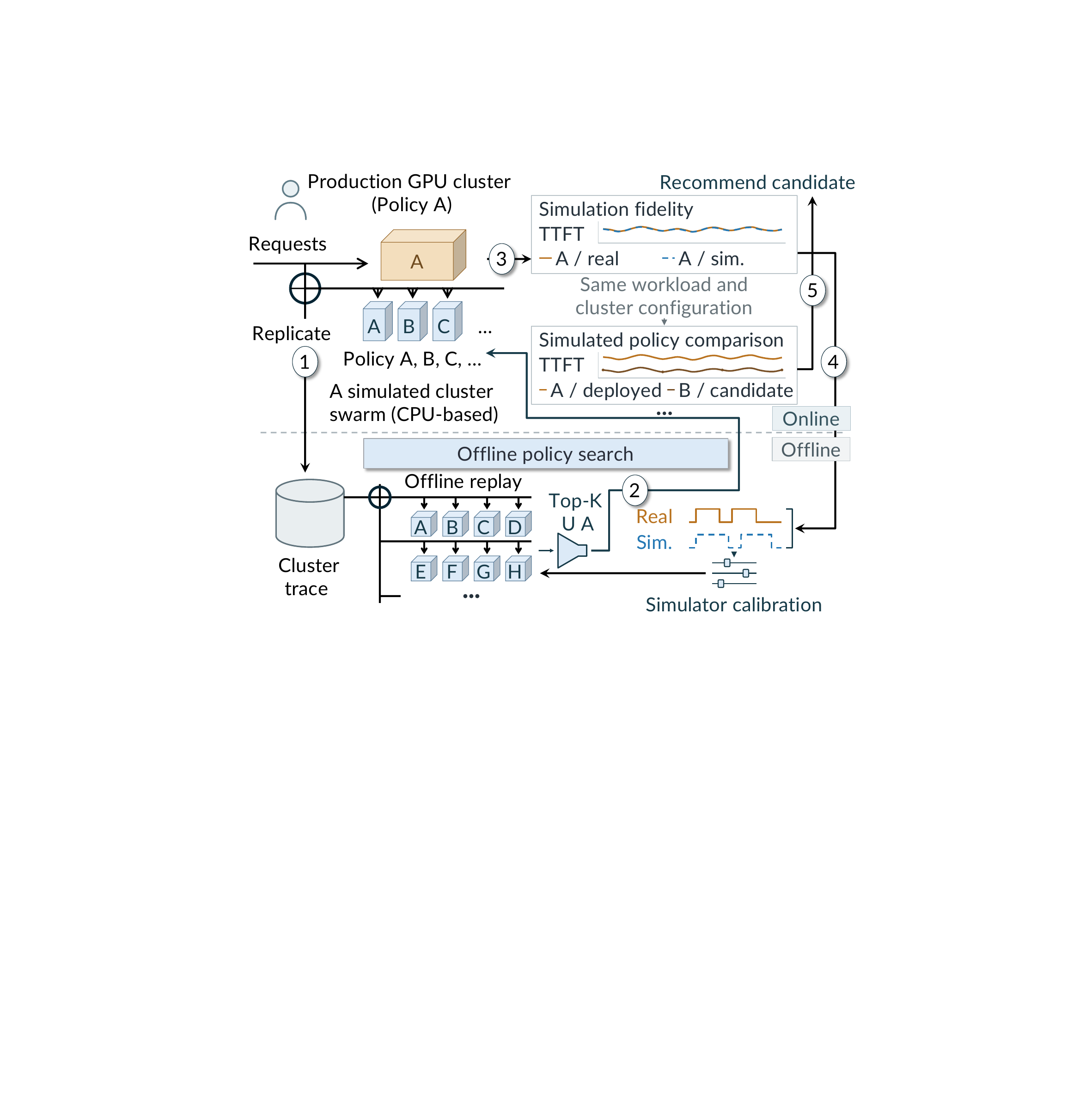}
    \end{minipage} \\[1pt]
    \begin{minipage}{\linewidth}
    {\color{black!25}\hrule height 0.3pt}
    \captionsetup{position=bottom,skip=1.5pt}
    \caption{\small{%
        Overview of {\sys}'s continual scheduling policy development loop for a
        serving cluster.
        Offline policy search selects top-$K$ candidates for online validation via
        shadow simulation.
    }}
    \label{fig:schedule-rsi}
    \end{minipage}
    \par\vspace{-8pt}
\end{figure}

\stitle{A policy development iteration.\,}
{\fig{fig:schedule-rsi}} shows the execution flow of one iteration, which consists of
five steps:

\etitle{\mbox{\ding{172}} Replicate and record cluster requests.\,}
    At the cluster's gateway, we replicate incoming requests and record them as traces
    for offline policy search.
    For each request, the trace records its arrival time, input and output lengths, and
    anonymized content.

\etitle{\mbox{\ding{173}} Offline policy search.\,}
    In an \emph{offline swarm} of simulated clusters, {\sys} uses autotuning to search
    over the candidate policies and their hyperparameter configurations.
    Each simulated cluster replays the latest time window (\eg one hour) of the
    recorded trace under one candidate and measures its serving performance.
    Because the trace provides request arrival times in advance, the simulator advances
    logical time without wall-clock waiting, enabling faster-than-real-time
    evaluation (\eg about $7\times$ real time; \textsection{\ref{sec:design-speed}}).
    Once the search reaches its computation budget or engineers stop it, {\sys} selects
    the top-$K$ candidates for online validation.

\etitle{\mbox{\ding{174}} Online policy validation.\,}
    The top-$K$ candidates are validated via shadow simulation in an \emph{online
    swarm} of $K+1$ simulated clusters: one runs the deployed policy, and $K$ run the
    candidates (one per cluster).
    At the cluster's gateway, we replicate the incoming requests to all $K+1$
    simulated clusters alongside the production GPU cluster.
    We record each request's production and simulated latencies (\eg TTFT), comparing the
    deployed policy's simulated latencies against production to check fidelity and each
    candidate against the deployed policy in simulation.
    The fidelity check passes when the mean absolute percentage error (MAPE) of the
    deployed policy's 5-minute mean TTFT stays within 8\% over six consecutive hours.

\etitle{\mbox{\ding{175}} Simulator calibration.\,}
    If the fidelity check fails, {\sys} reports per-module performance discrepancies
    against production logs to engineers for calibration (detailed in
    \textsection{\ref{sec:design-adaptation}}).
    After calibration, we re-run offline policy search and online validation with the
    calibrated simulator.
    In practice, we found that a cluster's calibrated simulator needs no recalibration
    unless its inference engine, model, or hardware changes.

\etitle{\mbox{\ding{176}} Recommend a candidate policy for deployment.\,}
    Once the fidelity check passes and a candidate outperforms the deployed policy in
    simulation over the same six hours, {\sys} recommends the best
    candidate to engineers for deployment.
    After deployment, the recommended policy becomes the deployed policy, and our
    online validation (\mbox{\ding{174}}) continuously checks the simulator's
    fidelity on it.

%% file: body/design.tex
\section{Faithful, Adaptable, and Efficient Cluster Simulation}
\label{sec:design}

\noindent
{\sys} simulates a cluster by running the evaluated policy on a router and modeling
request execution across its serving instances.
Although simulating a single instance has been well
studied~\cite{agrawal2024vidur,patel2024splitwise,cho2025llmservingsim2,feng2026frontier},
existing simulators lack the cluster-wide fidelity, rapid adaptation, and replay speed
required by {\sys}'s offline search and online validation.
Below, we first review how they model a serving instance, and then present our techniques
for designing {\sys}'s simulator
(\textsection{\ref{sec:design-fidelity}}--\textsection{\ref{sec:design-speed}}).

\begin{figure}[!t]
    \centering
    \includegraphics[width=.95\columnwidth,trim={138bp 329bp 172bp 79bp},clip]{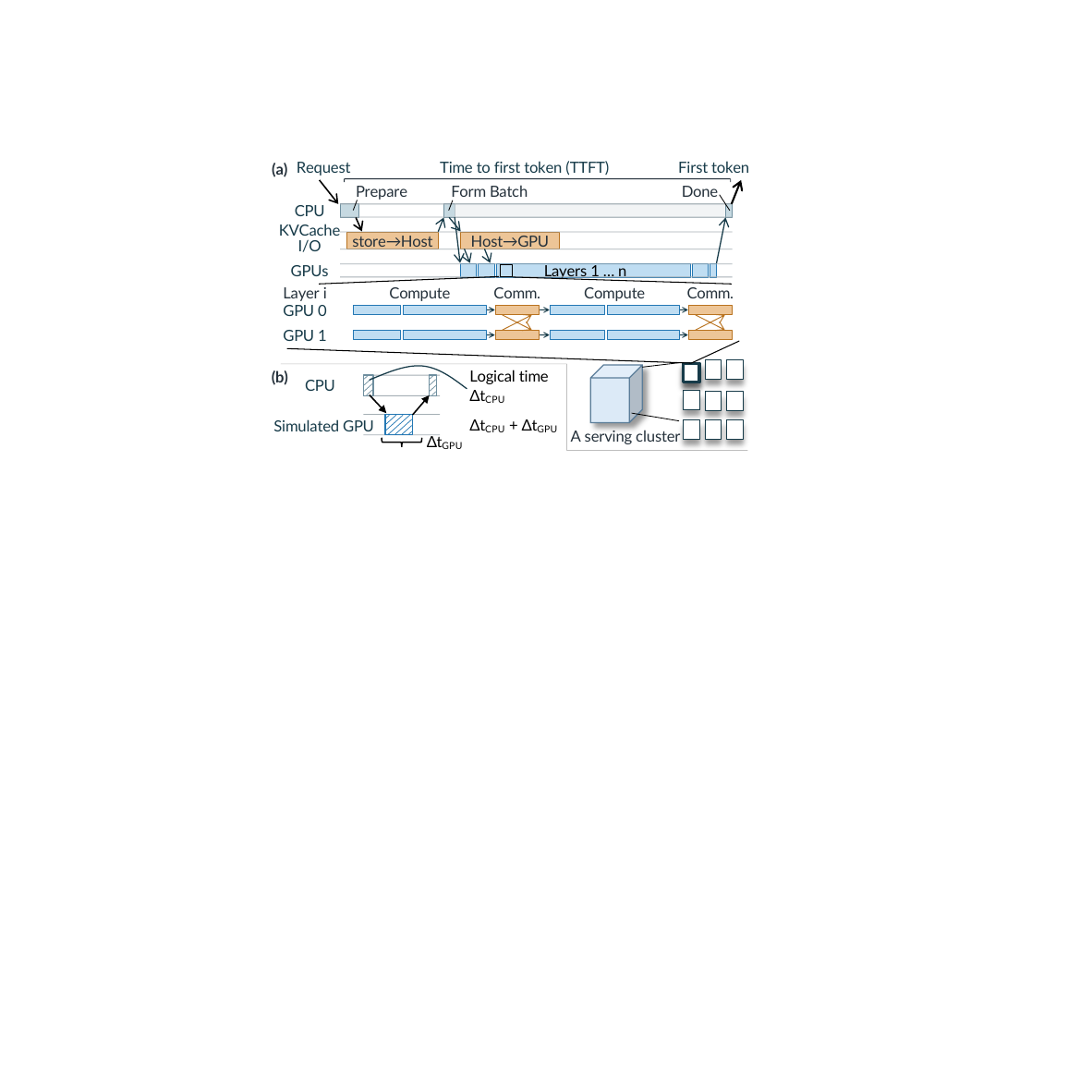}
    \captionsetup{belowskip=-11pt}
    \caption{\small{(a) Simplified execution graph of an instance (one request, up to its first token).
    (b) Advancing logical time without GPUs.}}
    \label{fig:sglang-request-first-token}
\end{figure}

\stitle{Preliminary: Simulating a serving instance.\,}
Existing simulators model a serving instance via discrete-event simulation: they represent
execution on each instance as a \emph{directed acyclic graph} (DAG) of events
({\fig{fig:sglang-request-first-token}}\,(a)), where nodes are CPU operations (\eg batch
formation), KVCache I/O (\eg remote fetches~\cite{qin2025mooncake}), and GPU computation
and communication, and edges are dependencies between events.
Each event starts when its dependencies finish and advances
\emph{logical time} by its simulated duration $\Delta t$ without wall-clock waiting
({\fig{fig:sglang-request-first-token}}\,(b)), so simulated request latencies (\eg TTFT) can
be derived from logical times.
GPU, network, and KVCache I/O event durations come from \emph{execution-time models}
profiled offline on target hardware and fitted with lightweight predictors.
To match real latencies, a simulator must capture the execution DAG and model event
execution times accurately.

\subsection{Simulating a Cluster Faithfully}
\label{sec:design-fidelity}

\noindent
While existing simulators focus on GPU execution within a single instance, simulating a
cluster accurately also requires modeling how the router interacts with instances to dispatch
requests, how instances share a global KVCache store, and how each instance executes its
CPU logic.
Below, we present three findings from modeling production clusters, illustrated in
{\fig{fig:fidelity-ladder}} on two representative clusters, {\modela} and {\modeld}
(cluster details are listed in \textsection{\ref{sec:eval}}):

\begin{figure}[t]
    \centering
    \includegraphics[width=\columnwidth]{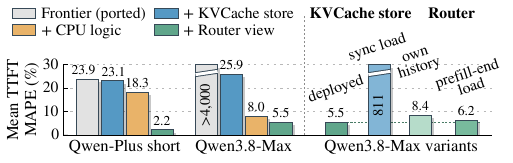}
    \captionsetup{belowskip=-11pt}
    \input{data/fidelity-mechanism-comparison-caption}
    \label{fig:fidelity-ladder}
\end{figure}

\stitle{Finding~1: How the router collects indicators is critical to cluster fidelity.\,}
Because the router selects instances based on scheduling indicators (\textsection{\ref{sec:bg}}),
any mismatch between the simulated and deployed router views changes routing decisions and
amplifies simulation errors across the cluster.
In practice, serving systems have not converged on how routers collect and update these
indicators.
For example, a router may estimate cached prefixes from its own routing history (\emph{own
history})~\cite{zheng2024sglang,llmd2025} or from KVCache status reported by
instances~\cite{ai-Dynamo,llmd2025,zhang2026lmetric}.
Meanwhile, to track instance load, a router may count a request as prefill load locally
until prefill ends (\emph{prefill-end load})~\cite{ai-Dynamo} or decode
ends~\cite{zheng2024sglang}, or synchronize it periodically from instances.
{\sys} therefore aligns how its router collects and updates indicators with production:
in {\fig{fig:fidelity-ladder}} (left), modeling the deployed indicator tracking
(\emph{+~Router view}) avoids underestimating queuing, lowering MAPE from 18.3\%
to 2.2\% on {\modela}.
On {\modeld} (right), aligning with the \emph{deployed} indicator tracking is also more
accurate than simulating open-source alternatives (\emph{own history} and
\emph{prefill-end load}).

\stitle{Finding~2: Non-GPU control flow is critical to cluster fidelity.\,}
Accurate GPU and network execution-time
models alone are insufficient,
because non-GPU control flow in the KVCache store and instance CPU logic can change both
the inputs and the triggering of GPU events.
For example, fetching KVCache from a global store~\cite{qin2025mooncake,lmcache,ai-Dynamo}
lets an instance skip GPU prefill for tokens computed on other instances; under high
KVCache reuse on {\modeld}, modeling this store (\emph{+~KVCache store} in
{\fig{fig:fidelity-ladder}}, left) lowers MAPE from over 4{,}000\% in our port of
Frontier~\cite{feng2026frontier} to 25.9\%.
Moreover, modeling KVCache read time alone is insufficient:
{\company}'s engine (\emph{deployed}) overlaps transfers with computation by starting batch
execution once part of the KVCache is read.
Compared with simulating an open-source synchronous design~\cite{lmcache}, which
starts GPU execution only after reading all KVCache (\emph{sync load} in
{\fig{fig:fidelity-ladder}}, right), modeling this overlap lowers {\modeld}'s MAPE from
811\% to 5.5\%.
Similarly, although an instance's CPU execution time is short, its CPU logic decides
when arrived requests enter a GPU step and how they form a batch.
Thus, modeling the deployed CPU logic (\emph{+~CPU logic} in
{\fig{fig:fidelity-ladder}}, left) lowers MAPE from 25.9\% to 8.0\% on {\modeld}.

\stitle{Finding~3: Customizing the simulator to each serving stack is critical to cluster fidelity.\,}
Because router, KVCache-store, and CPU mechanisms vary across open-source serving stacks
and vendors, a simulator built for one stack can incur large errors on clusters running
another.
Fortunately, thanks to existing simulators~\cite{agrawal2024vidur,feng2026frontier},
we do not need to build each simulator from scratch:
{\sys} extends their discrete-event abstractions to model the router, KVCache store, and
instance CPU logic as modular components that off-the-shelf coding agents can quickly
customize to each stack and update across changes, as we detail in
\textsection{\ref{sec:design-adaptation}}.

\subsection{Calibrating and Adapting Simulators Quickly}
\label{sec:design-adaptation}

\begin{figure}[t]
    \centering
    \includegraphics[width=\columnwidth]{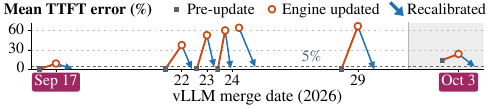}
    \captionsetup{belowskip=-11pt}
    \caption{\small{Simulator error in mean TTFT before each update (\emph{Pre-update}),
    after updating vLLM without updating the simulator (\emph{Engine updated}), and after
    recalibration (\emph{Recalibrated}) across seven vLLM changes on Qwen3-30B-A3B with
    two H20 GPUs (see \appref{sec:engine-adaptation}).}}
    \label{fig:engine-adaptation-timeline}
\end{figure}

\nospacestitle{Motivation: Frequent changes break simulator accuracy.\,}
A cluster simulator must be calibrated for each cluster and recalibrated upon cluster
changes (\eg engine, model, or parallelism), which occur frequently in production
({\fig{fig:serving-condition-change-frequency}}\,(a)) and open-source engines: across
seven vLLM updates in 16~days ({\fig{fig:engine-adaptation-timeline}}), omitting an
update raises mean TTFT error to 8.9--66.9\% (vs.\ $<$5\% recalibrated).
As updates can arrive within a day, recalibration must keep pace quickly so {\sys} can
continue tuning policies.

\begin{figure}[t]
    \centering
    \includegraphics[width=\columnwidth]{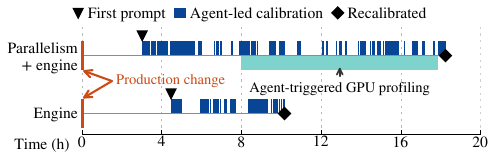}
    \captionsetup{belowskip=-11pt}
    \caption{\small{Simulator recalibration timeline after two production changes on {\modeld}.}}
    \label{fig:adaptation-timeline}
\end{figure}

\stitle{Calibrating simulators quickly.\,}
Both initial calibration for a cluster (\textsection{\ref{sec:overview}}) and
recalibration after a production change follow the same two tasks:
(1)~aligning the \emph{execution DAG} across cluster and engine modules
(\textsection{\ref{sec:design-fidelity}}, {\fig{fig:sglang-request-first-token}}\,(a)) and
(2)~profiling (or re-profiling) \emph{GPU execution-time models} when kernels,
collectives, or parallelism differ.
Below, we describe two findings that let engineers use coding agents to calibrate a
simulator and recalibrate it within 24~hours after a production change.
For example, across two updates on {\modeld} ({\fig{fig:adaptation-timeline}}), a
joint parallelism and engine update required both DAG alignment
and GPU re-profiling over 18.2~hours, whereas an engine-only update
needed only DAG alignment and finished in 10.2~hours.

\stitle{Finding~4: Localizing errors to modular components lets coding agents align
the execution DAG quickly without overfitting.\,}
{\sys} modularizes the router, KVCache store, and instance CPU/GPU logic to mirror the
deployed cluster (\textsection{\ref{sec:design-fidelity}}).
During calibration or recalibration, {\sys} compares each module's simulated latency
against production logs.
For example, it checks queuing and batch formation for router and CPU logic, KVCache
loading for the KVCache store, and prefill for GPU execution.
This comparison lets coding agents quickly locate which module diverges.
To fix the diverging module, we give the agent this per-module discrepancy report, the
deployed codebase (or the update's source diff), the deployment configuration, and a
recorded anonymized trace.
We then prompt it to inspect the module's implementation or configuration, update it, and
replay the trace until the simulation error is small.

Per-module localization also prevents overfitting: coding agents are effective at
achieving a given goal, but without it they may tune whichever module improves accuracy
on the trace rather than in real execution.
For example, when we initially calibrated the simulator on {\modeld}, we simply asked an
agent to bring TTFT error on a recorded trace within 5\%.
The agent attributed the gap to a hardware difference between our profiling
machine and production (which was wrong), and multiplied all step times from
the GPU execution-time model by scaling factors chosen to minimize TTFT error.
However, it overfitted the trace, and later we still found significant error during
online validation.

\begin{table}[t]
    \centering
    \small
    \captionsetup{position=top,belowskip=0pt}
    \caption{How LLM serving simulators model GPU execution.}
    \label{tab:execution-granularity}
    \setlength{\tabcolsep}{1.5pt}
    \begin{tabularx}{\columnwidth}{>{\raggedright\arraybackslash}X l}
        \toprule
        \textbf{System} & \textbf{Forward-pass simulation model} \\
        \midrule
        \rowcolor{black!6}
        {\sys} & 1. Agent-derived DAG \\
        \addlinespace[2pt]
        Frontier~\cite{feng2026frontier} and others~\cite{agrawal2024vidur,cho2025llmservingsim2,xu2026aiconfigurator} &
            2. Developer-provided DAG \\
        \addlinespace[2pt]
        \rowcolor{black!6}
        SplitwiseSim~\cite{patel2024splitwise}; see also~\cite{bambhaniya2026mist} &
            3. Single-node forward pass \\
        \bottomrule
    \end{tabularx}
    \par\vspace{-8pt}%
\end{table}

\begin{figure}[t]
    \centering
    \includegraphics[width=\columnwidth]{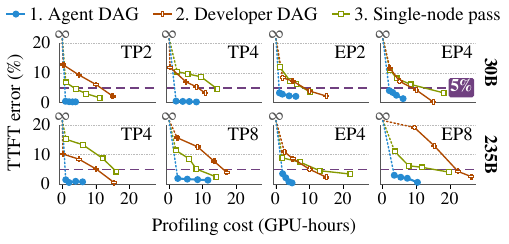}
    \captionsetup{belowskip=-12pt}
    \caption{\small{Mean TTFT error (averaged over two traces) vs.\ profiling cost for the
    three methods in Table~\ref{tab:execution-granularity}, on two MoE models:
    30B total parameters (3B active) and 235B total parameters (22B active).
    TP and EP denote tensor and expert parallelism.}}
    \label{fig:simulator-profiling-pareto}
\end{figure}

\stitle{Finding~5: Extracting an exact kernel-level forward-pass DAG reduces GPU
profiling cost.\,}
Existing simulators model a GPU forward pass either as one black-box event
(\emph{Single-node forward pass} in Table~\ref{tab:execution-granularity}) or as a
hand-crafted DAG of coarse operators and collectives (\emph{Developer-provided DAG}, \eg
Frontier~\cite{feng2026frontier}).
In both, each event's execution-time model is a lightweight predictor (\eg linear
interpolation or a random forest) that estimates event duration from input shapes such as
batch token count and sequence lengths.
Fitting these predictors requires GPU profiling---measuring real execution times across
varied inputs on target GPUs.

To recalibrate quickly after an engine change, predictors must reach target accuracy with
minimal GPU profiling time.
We find that
fitting one predictor per GPU kernel and collective in an exact kernel-level DAG reaches
the target accuracy with far fewer profiling GPU-hours than modeling the pass as one
black-box event or as a coarse operator DAG ({\fig{fig:simulator-profiling-pareto}}).
This is because a coarse node (\eg a full pass or a multi-kernel operator) bundles
multiple kernels and collectives, making its duration a complex function
that requires many profiled inputs to fit.
In contrast, a kernel-level DAG captures execution dependencies (\eg launch and
communication overlap) explicitly, so each predictor fits a much simpler function.

One issue is that
manually building and maintaining an exact kernel-level DAG is tedious and
error-prone, as one logical operator often launches multiple GPU kernels that change
across engines and updates.
This may be why Frontier uses one aggregate latency estimate for the expert up-projection,
activation, and down-projection,
 whereas the engine executes them as separate GPU kernels.
{\sys} instead uses coding agents to extract the exact kernel-level forward-pass DAG
from engine code and GPU profiler logs (\emph{Agent-derived DAG}) and fits a separate
predictor for each kernel and collective.
Across all eight parallel configurations in {\fig{fig:simulator-profiling-pareto}}, {\sys}
reduces mean TTFT error below 5\% in 1--3.4~GPU-hours, compared with 10--22~GPU-hours for
Frontier and 4--20~GPU-hours for the \emph{Single-node forward pass} model.
Note that {\fig{fig:simulator-profiling-pareto}} evaluates smaller, simpler open-source
models, whereas {\modeld} in {\fig{fig:adaptation-timeline}} takes longer to profile
because it serves a much larger and more complex model.

\subsection{Simulating a Cluster Efficiently}
\label{sec:design-speed}

\begin{figure}[t]
    \centering
    \includegraphics[width=\columnwidth,trim={0bp -1.5bp 0bp 0bp},clip]{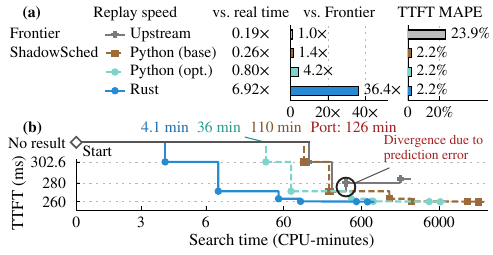}
    \captionsetup{belowskip=-12.5pt}
    \caption{\small{(a) At production scale, {\sys} (Rust) replays the trace at $36.4\times$ the
    speed of upstream Frontier ($6.92\times$ vs.\ $0.19\times$ real time).
    TTFT MAPE is from \fig{fig:fidelity-ladder}.
    (b) Policy search on {\modela} (single-threaded CPU time).}}
    \label{fig:replay-speed-search}
\end{figure}

\noindent
Comparing policies requires replaying each on a recorded trace, where simulation speed
matters for two reasons:
(1)~the search space is large, \eg candidate policies may span hundreds to thousands of
hyperparameter configurations; and
(2)~each evaluation trial must replay a sufficiently long trace (at least one hour in
our setup) to warm KVCache before simulated performance matches online serving.

Existing simulators do not target fast cluster-scale replay (\eg upstream
Frontier~\cite{feng2026frontier} runs at only $0.19\times$ real time at production scale;
{\fig{fig:replay-speed-search}}\,(a)), leaving room for speedup:

\stitle{Finding~6: Targeted optimizations suffice for fast cluster simulation.\,}
Building on Frontier, {\sys} applies three optimizations while preserving
accuracy, reaching $6.92\times$ real time ($36\times$ faster than upstream Frontier;
{\fig{fig:replay-speed-search}}\,(a)):
(1)~reducing predictor computation---computing shared input features once per batch across
operators, reusing predicted kernel durations across structurally identical
layers in each batch, and replacing random forests with linear regression for operators
whose execution time scales linearly with input size (\eg KVCache writes);
(2)~optimizing KVCache prefix matching by asynchronously looking up cached blocks for
different requests before scheduling; and
(3)~implementing the simulator in Rust instead of Python.
Note that our Frontier port's higher error in (a) (23.9\% vs.\ 2.2\% MAPE) is simply
because it is not calibrated to our cluster (\textsection{\ref{sec:design-fidelity}}).

{\fig{fig:replay-speed-search}}\,(b) further shows how faster replay accelerates policy
search: {\sys} (\emph{Rust}) finishes its first trial in 4~CPU-minutes (vs.\
126~CPU-minutes with our Frontier port) and finds a policy with 13\% lower mean TTFT
within 52~CPU-minutes.
Interestingly, simulation inaccuracy also hurts search quality: with Frontier, inaccurate
TTFT predictions mislead the search into replacing a better policy with a worse one,
ending with only a 6\% TTFT reduction.

%% file: data/fidelity-mechanism-comparison-caption.tex
\caption{\small{%
Mean absolute percentage error (MAPE) in 5-minute mean TTFT against production.
Left: adding {\sys}'s components in order to our port of Frontier~\cite{feng2026frontier}.
Right: replacing one mechanism in {\modeld}'s \emph{deployed} simulator with an
open-source design from LMCache~\cite{lmcache} (\emph{sync load}),
SGLang~\cite{zheng2024sglang} (\emph{own history}), or Dynamo~\cite{ai-Dynamo}
(\emph{prefill-end load}).
}}

%% file: body/eval.tex
\begin{figure*}[t]
    \centering
    \includegraphics[trim={0bp -1.75bp 0bp 0bp},clip]{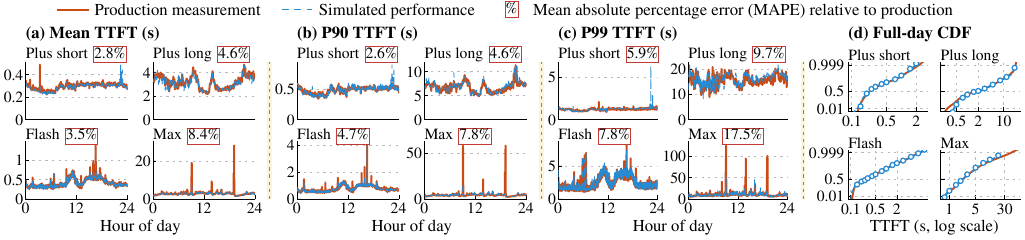}
    \captionsetup{belowskip=-9pt}
    \caption{\small{%
    Production and {\sys} TTFT under the deployed policy over one day per cluster.
    }}
    \label{fig:fidelity-day-by-model}
\end{figure*}

\section{Evaluation}
\label{sec:eval}

\begin{table}[t]
    \centering
    \captionsetup{position=top,belowskip=\dimexpr\topskip-\ht\strutbox\relax,skip=3pt}
    \caption{Representative production clusters. Each contains thousands of GPUs
    except {\modelb} (hundreds); {\modela} and {\modelb} serve short and long requests of
    the same MoE model. TP, CP, and EP denote tensor, context, and expert parallelism.}
    \label{tab:eval-models}
    \small
    \setlength{\tabcolsep}{4.2pt}
    \begin{evalmodeltabular}
        \toprule
        Cluster & Total (active) params. & Attention & Parallelism \\
        \midrule
        \rowcolor{black!6}
        {\modelabshort} & 150B (15B) & Full & TP4 \\
        {\modelcshort} & 177B (7B) & Linear + sparse & CP4EP4 \\
        \rowcolor{black!6}
        {\modeldshort} & 2.4T (95B) & Full + linear & TP8EP8 \\
        \bottomrule
    \end{evalmodeltabular}
\end{table}

\noindent
We evaluate {\sys} to answer the following questions:
\begin{itemize}[leftmargin=*,itemsep=2.5pt,parsep=0pt,topsep=4pt]
\item Does {\sys} faithfully reproduce production latency across clusters and
    remain accurate across days? (\textsection{\ref{sec:eval-fidelity}})
\item Can {\sys} develop better policies? (\textsection{\ref{sec:eval-improve}})
\item When is {\sys}'s simulator inaccurate, and how often does that arise in
    production? (\textsection{\ref{sec:eval-fall-short}})
\end{itemize}

\stitle{Evaluated production clusters.\,}
Although {\company} operates many serving clusters (\textsection{\ref{sec:motiv}}), we
evaluate {\sys} on mainstream, large-scale clusters where serving performance has the
largest impact on user-facing latency and GPU cost.
We deploy {\sys} across four representative clusters (Table~\ref{tab:eval-models}) and
multiple similar-scale counterparts.
Each cluster contains thousands of GPUs---except {\modelb} (hundreds), which serves long
requests of the same model as {\modela}.
Every cluster serves a large MoE model with multi-GPU parallelism; for example, {\modeld}
runs a 2.4T-parameter (95B-active) model under hybrid TP8EP8 (8-way TP and EP).
{\modelc} and {\modeld} further adopt hybrid attention, combining linear
with sparse and full attention, respectively.
Every cluster also uses a hierarchical global KVCache store~\cite{qin2025mooncake}
across CPU DRAM and remote SSDs.

We currently deploy {\sys} on prefill-only clusters, including all four in
Table~\ref{tab:eval-models}, for two reasons.
First, policy tuning is needed mainly on prefill-only and PD-colocated clusters, where
routers must balance KVCache reuse against load
({\fig{fig:prod-routing-weight-changes-per-week}}).
Second, PD-disaggregated serving is the mainstream deployment method at {\company}.

\subsection{Shadow Simulation Fidelity and Its Resource Usage}
\label{sec:eval-fidelity}

\nospacestitle{Setup.\,}
We report simulation fidelity across the four representative clusters in
Table~\ref{tab:eval-models} over 7--12 days per cluster; the durations differ because
limited engineering manpower prevented us from deploying {\sys} on all clusters at once.
For each cluster, {\sys} replicates all incoming requests at the gateway to a CPU-based
simulated cluster running the deployed policy and configuration while tracking the
production instance count.
We collect both production and simulated TTFT directly from the production dashboard and
measure fidelity by MAPE: the absolute error of simulated TTFT relative to production in
each short interval (\eg 5 minutes), averaged across the observation window.

\begin{figure}[t]
    \centering
    \includegraphics[trim={0bp -2.5bp 0bp 0bp},clip]{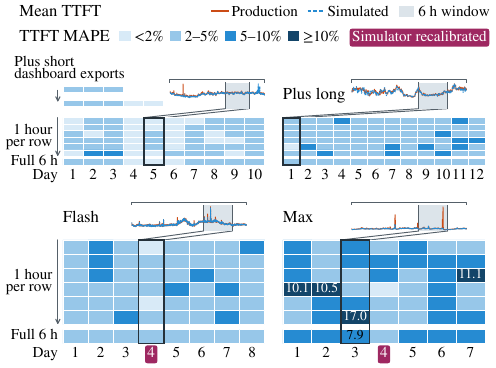}%
    \llap{\raisebox{2.5bp}{\input{data/ttft-fidelity-across-days-v1-labels.tex}}}
    \captionsetup{belowskip=-1pt}
    \caption{\small{%
    Mean absolute percentage error (MAPE) in 5-minute mean TTFT of {\sys} against
    production across observed days, over six daily peak-traffic hours (14:00--20:00 or
    15:00--21:00).
    }}
    \label{fig:fidelity-week-by-model}
\end{figure}

\stitle{Fidelity results within a day.\,}
{\fig{fig:fidelity-day-by-model}} compares simulated and production TTFT over a full day
and shows our simulated clusters have high fidelity in the mean and tail:
for {\modela}, {\modelb}, and {\modelc} in (a)--(c), the MAPE stays under 5\% for
the mean and P90 TTFT and under 10\% for P99.
The simulation also reproduces short-term changes such as {\modelc}'s latency spike, and
it matches both tails of the full-day TTFT distribution in (d).
{\modeld} has higher MAPE (about 8\% for the mean and P90, and 18\% for P99) because
this day, Day~3 in {\fig{fig:fidelity-week-by-model}}, comes before its recalibration and
includes queuing during short bursts, as we explain in
\textsection{\ref{sec:eval-fall-short}}.

\stitle{Fidelity results across days.\,}
{\fig{fig:fidelity-week-by-model}} further shows that our single-day fidelity holds across
days, reporting the 5-minute mean TTFT MAPE in each hour and over the full six-hour
peak-traffic window (\eg 14:00--20:00) of each day.
Across all 30 six-hour windows of {\modela}, {\modelb}, and {\modelc}, the window MAPE
stays below 5\%, and no individual hour reaches 10\%.
Moreover, the simulator remains accurate across days without frequent updates: {\modela}
and {\modelb} use the same simulator without recalibration.
For {\modelc} and {\modeld}, we observed higher errors before Day~4 and spent time
recalibrating their simulator profiles (\textsection{\ref{sec:design-adaptation}}),
rolling out the updated profiles on Day~4; neither cluster needed further recalibration
over its remaining days.
Finally, as before, {\modeld} has higher six-hour errors (5--8\%) and a few
high-error hours (up to 17\%), because request bursts cause queuing delays that remain
challenging to simulate (also analyzed in \textsection{\ref{sec:eval-fall-short}}).

\begin{table}[t]
    \centering
    \small
    \captionsetup{position=top,belowskip=0pt,skip=3pt}
    \caption{Maximum GPUs of prefill instances that {\sys} simulates per CPU machine
    (8~vCPUs, 16\,GB RAM).}
    \label{tab:eval-vm-capacity}
    \setlength{\tabcolsep}{1.8pt}
    \begin{tabularx}{\columnwidth}{@{}l *{4}{>{\centering\arraybackslash}X}@{}}
        \toprule
        Cluster & {\modelashort} & {\modelbshort} & {\modelcshort} & {\modeldshort} \\
        \midrule
        Max. simulated GPUs & 64 & 40 & 32 & 24 \\
        CPU machine / host vCPUs & 0.63\% & 1.00\% & 1.25\% & 1.67\% \\
        \bottomrule
    \end{tabularx}
    \par\vspace{-6pt}
\end{table}

\stitle{Resource usage of the simulated cluster.\,}
Table~\ref{tab:eval-vm-capacity} shows that shadow simulation incurs low CPU overhead
alongside the production clusters.
Each CPU machine simulates prefill instances spanning 24--64~GPUs, consuming under 2\%
as many vCPUs as the corresponding production serving hosts (an average of 160 logical
CPUs per 8-GPU host).
CPU memory bottlenecks how many GPUs each machine can simulate, as different workloads
and models require different amounts of metadata (\eg the prompt tokens of in-flight
requests) to track execution state.
As resource usage is already small, we do not optimize it further; if needed,
offloading metadata to disk could address this bottleneck.
\subsection{Improving LLM Scheduling in the Wild}
\label{sec:eval-improve}

\noindent
With simulation fidelity confirmed (\textsection{\ref{sec:eval-fidelity}}), we next use
{\sys} to improve scheduling policies on three clusters: two in large-scale production
rollouts ({\modela}, {\modeld}, and their counterparts), and one in simulation on
{\modelc}, which was replaced by a newer model during tuning; we omit {\modelb} due to
its smaller scale (Table~\ref{tab:eval-models}).

\stitle{Setup.\,}
In Cases~1--3, {\sys} uses autotuning to find better policies and hyperparameters over
{\company}'s existing scheduling indicators, rather than developing new policies from
scratch:
(1) configuration updates over existing indicators can be hot-patched on running clusters,
making rollout fast; and
(2) adding a new policy requires extending multiple infrastructure layers (\eg the
gateway, router, and inference engine), lengthening deployment cycles.
Thus, Case~4 reports simulation results on a policy developed by coding agents.

\begin{figure}[t]
    \centering
    \includegraphics[width=\linewidth,trim={0bp -1.25bp 0bp 0bp},clip]{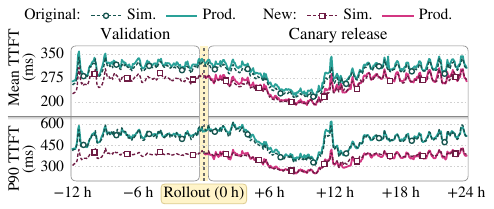}
    \captionsetup{skip=-3pt,belowskip=-3pt}
    \caption{\small{%
    Mean and P90 TTFT of {\modela} in 5-minute intervals before and after rolling out
    {\sys}'s new policy.
    }}
    \label{fig:qwen-plus-policy-canary-by-time}
\end{figure}

\stitle{Case~1: Optimizing a long-lived cluster
({\fig{fig:qwen-plus-policy-canary-by-time}}).\,}
Although {\modela} had operated stably for several months, {\sys} found a policy that
reduced its production mean and P90 TTFT by 13\% and 27\%, after searching 212
candidate configurations offline and validating the top-1 candidate online ($K=1$).
As shown in {\fig{fig:qwen-plus-policy-canary-by-time}}, during the 12-hour
\emph{Validation} before rollout, (1) {\sys} matched production under the deployed
(original) policy (under 3\% MAPE), and (2) the new policy achieved 11\% and 25\% lower
simulated mean and P90 TTFT.
Because this improvement was stable, engineers started a 24-hour 1:1 \emph{Canary
release}.
Our canary release preserved cluster scale: {\company} runs four independent
clusters of similar scale, and engineers updated two to the
new policy while keeping two on the original policy.
During the canary release, {\sys} also matched production under the new policy within 3\%
MAPE.
Because the new policy preserved these gains in production,
it has been fully deployed to all clusters serving
this model at a similar scale on the same hardware.

\begin{figure}[t]
    \centering
    \includegraphics[width=\linewidth,trim={0bp -1.25bp 0bp 0bp},clip]{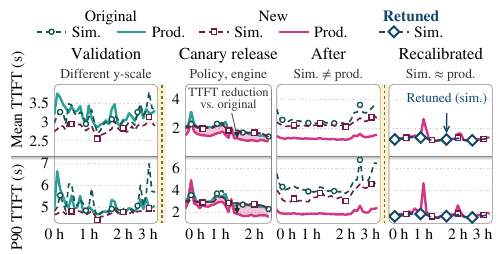}
    \captionsetup{belowskip=-6pt}
    \caption{\small{%
    Mean and P90 TTFT of {\modeld} in 5-minute intervals across a joint rollout of {\sys}'s
    new policy and a new inference engine, followed by recalibrating the simulator.
    }}
    \label{fig:qwen-max-rollout-by-time}
\end{figure}

\stitle{Case~2: Rolling out a major cluster upgrade
({\fig{fig:qwen-max-rollout-by-time}}).\,}
On {\modeld}, which serves a recently released model, a policy found by {\sys} was adopted in
a major upgrade alongside updates to the KVCache store and inference engine.
Notably, during policy search, we were unaware of these other updates, which gave us
empirical data to answer two questions: (1) whether {\sys}'s simulator could quickly catch
up with the upgraded engine, and (2) whether the policy tuned on the old engine remained
effective.

As shown in {\fig{fig:qwen-max-rollout-by-time}}, before the upgrade (\emph{Validation}),
{\sys} closely matched production, and the new policy had about 9\% lower mean and P90
TTFT in simulation.
During \emph{Canary release} (which reduced production mean and P90 TTFT by 30\% and 21\%)
and \emph{After} (full-scale deployment), {\sys}'s simulation diverged
from production as expected, as it still modeled the old engine.
Once we recalibrated the simulator (\textsection{\ref{sec:design-adaptation}}), accuracy
recovered (\emph{Recalibrated}, about 5\% MAPE in mean TTFT).
More interestingly, on the recalibrated simulator, the policy tuned on the old engine
performed similarly to a newly retuned one, which reduced simulated mean and P90 TTFT
by at most 3\%, though it was better at the tail.
Given this marginal gain, we did not roll it out.

\begin{figure}[t]
    \centering
    \includegraphics[width=\columnwidth]{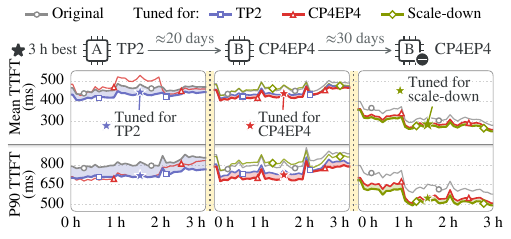}
    \captionsetup{belowskip=-3.5pt}
    \caption{\small{%
    Simulated mean and P90 TTFT of {\modelc} under TP2 on GPU type~A, CP4EP4 on GPU
    type~B, and after a scale-down.
    }}
    \label{fig:routing-policy-retuning-timeline}
\end{figure}

\stitle{Case~3: Retuning a changing cluster
({\fig{fig:routing-policy-retuning-timeline}}).\,}
Although the policy tuned on the old engine performed relatively well in Case~2, this does
not always hold, as seen on {\modelc}.
As this cluster was retired before rollout, we evaluate its original and
{\sys}-tuned policies in simulation, replaying three-hour production traces across its
serving conditions.

{\fig{fig:routing-policy-retuning-timeline}} shows how the best-performing policy shifted
as {\modelc} evolved through two major changes.
First, after about 20 days, a hardware migration from GPU type~A to type~B led engineers
to switch parallelism from TP2 to CP4EP4.
Second, about 30 days later, the cluster scaled down as traffic dropped before it was
retired.
We can see that: (1) in each condition, the policy tuned for that condition achieves the
lowest mean and P90 TTFT (7--11\% and 11--16\% below the original policy); and (2)
unlike Case~2, keeping the previous condition's policy leaves a clear gap---retuning
further reduces mean and P90 TTFT by 2--4\% and about 5\% across the two changes.

\input{body/rsi-independent-day.tex}

\stitle{Case~4: Developing a new policy with coding agents
({\fig{fig:qwen-plus-rsi-independent-day}}).\,}
On {\modela}, a coding agent in {\sys} developed a new policy that further
reduced simulated mean and P95 TTFT by 8\% and 13\% over {\sys}'s tuned policy.
The developed policy (detailed in \appref{sec:discuss}) is complex, yet our initial
analysis finds its design reasonable: for example, whereas existing policies count load in
requests or tokens, the agent measures it as the estimated time until the request would
finish prefill on each instance.
Moreover, the agent introduced non-intuitive formulas and new hyperparameters (\eg a
penalty of 16 score points per 50\,ms of this time) hard for
engineers or autotuning to find.
We have not yet deployed it, as its complexity requires further ablation and
production-router code changes.

\subsection{Understanding Simulator Inaccuracy}
\label{sec:eval-fall-short}

\noindent
Across our deployments, errors remaining after simulator calibration stem from queuing.

\begin{figure}[t]
    \centering
    \includegraphics[width=\columnwidth,trim={0bp 0.25bp 0bp 0bp},clip]{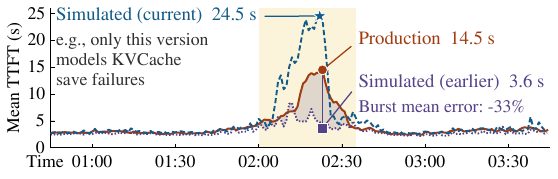}
    \captionsetup{belowskip=-4pt}
    \caption{\small{%
    Mean TTFT of {\modeld} around a burst (shaded) in production, in {\sys}
    (\emph{Simulated (current)}), and in an earlier simulator version (\emph{Simulated (earlier)}).
    }}
    \label{fig:qwen-max-saturation-drift}
\end{figure}

\stitle{A concrete case due to queuing.\,}
{\fig{fig:qwen-max-saturation-drift}} shows a latency spike from queuing during a burst on {\modeld}.
The case is representative because it is
worsened by an engine bug that skips KVCache saves for a
step upon a NaN check failure (5--17\% of saves fail, so later requests recompute prefixes).
Without modeling this bug, our earlier simulator (\emph{Simulated
(earlier)}) misses the queue buildup and underestimates burst mean TTFT by 33\%.
Modeling it in {\sys} (\emph{Simulated (current)}) reproduces the spike
but still has a 48\% error over the burst (peaking at 24.5\,s), as
queuing accumulates errors.

\stitle{Analysis of simulation errors under queuing.\,}
Suppose requests arrive at rate $\lambda$ and the cluster serves them at rate $\mu$.
Under queuing ($\lambda > \mu$), queues grow at rate $\lambda - \mu$, so a relative error
$\epsilon$ in $\mu$ changes queue length by $\epsilon\mu T$ after $T$ seconds, shifting
queuing delay by $\Delta W(T) \approx (\epsilon\mu T)/\mu = \epsilon T$ (\eg $\epsilon = 1\%$
adds 1.2\,s of wait error in two minutes).

\stitle{Is such queuing common?\,}
Empirically, sustained queuing is uncommon as it hurts SLOs
significantly: engineers quickly fix such bugs or add GPUs (\eg for insufficient capacity).

%% file: data/ttft-fidelity-across-days-v1-labels.tex
\setlength{\unitlength}{1bp}\begin{picture}(237.79,0)%
\fontsize{7.25bp}{8.7bp}\selectfont\hypersetup{linkcolor=black}%
\put(104.34,139.18){\makebox[0pt]{\raisebox{\depth}{detailed results: Fig.~\ref{fig:fidelity-day-by-model}\,(a)}}}%
\put(196.42,139.18){\makebox[0pt]{\raisebox{\depth}{detailed results: Fig.~\ref{fig:fidelity-day-by-model}\,(a)}}}%
\put(90.77,80.46){\makebox[0pt]{\raisebox{\depth}{detailed results: Fig.~\ref{fig:fidelity-day-by-model}\,(a)}}}%
\put(196.42,80.46){\makebox[0pt]{\raisebox{\depth}{detailed results: Fig.~\ref{fig:fidelity-day-by-model}\,(a)}}}%
\end{picture}%

%% file: body/rsi-independent-day.tex
\begin{figure}[t]
    \centering
    \includegraphics[width=\columnwidth]{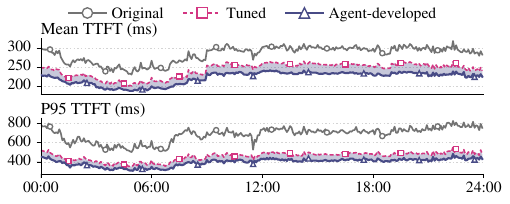}
    \captionsetup{belowskip=-3pt}
    \caption{\small{%
    Simulated mean and P95 TTFT on {\modela} over one day under the original policy,
    the same policy with {\sys}-tuned weights, and a new policy developed by a coding agent.
    }}
    \label{fig:qwen-plus-rsi-independent-day}
\end{figure}

%% file: body/related.tex
\section{Related Work}
\label{sec:related}

\nospacestitle{LLM serving and request scheduling.\,}
Besides the intra-cluster scheduling policies in \textsection{\ref{sec:bg}},
recent work explores other goals or methods~\cite{mei2025helix,shubha2026adagen}; all
can be evaluated and tuned via {\sys} per cluster.
Meanwhile, inference engine
optimizations~\cite{yu2022orca,kwon2023vllm,agrawal2024sarathiserve,zhu2025nanoflow,yao2025cacheblend}
shift serving conditions, and we show {\sys} quickly adapts to updates in
production-grade engines serving complex models.
Finally, prior production studies characterize LLM serving
workloads~\cite{xiang2026servegen,wang2025kvcachewild,nixon2026yearllm}, whereas we
characterize deployed scheduling policies.

\stitle{LLM inference simulation.\,}
Unlike the offline simulators discussed in \textsection{\ref{sec:design}}
(and~\cite{guhathakurta2026blis}), {\sys} models cluster-wide routing, KVCache-store,
and CPU behaviors and checks fidelity continuously in production.
Dooly~\cite{kim2026dooly} reduces cross-configuration profiling, orthogonal to {\sys}'s
per-configuration reduction.
Other work~\cite{qin2026phantora,agrawal2026revati} runs system CPU code directly to avoid
CPU modeling and profiling, but still needs GPU profiling and we found it slower than
simulation.

\stitle{Evaluating and tuning changes for production.\,}
Prior work validates production changes via pre-deployment
checks~\cite{verma2015borg,chow2024servicelab,sun2020ctest,zhai2020cloudcanary} or
online monitoring and testing~\cite{yoon2024fbdetect,canini2011dice,yabandeh2009crystalball},
as offline or noisy evaluation can
mislead~\cite{yan2020puffer,alomar2023causalsim,cheng2025barbarians,freischuetz2026luckiest}.
We find similar pitfalls when tuning LLM scheduling, and {\sys} addresses them via
in-production shadow simulation.

%% file: body/concl.tex
\section{Conclusion}
\label{sec:concl}

\noindent
We contribute the first large-scale characterization of intra-cluster LLM request
scheduling policies in the wild, showing they vary widely and change continually as no
single policy with fixed hyperparameters fits shifting serving conditions.
We thus present {\sys} to continually customize per-cluster policies on full-scale, CPU-based
simulated clusters, combining offline trace search with \emph{in-production shadow
simulation} to validate candidates before deployment.
We also build a faithful, fast cluster simulator that can be recalibrated within a day.
Over one month at {\company} across multiple thousand-GPU clusters, {\sys} faithfully
reproduced online performance and found better policies now deployed to
production clusters serving the same models at similar scale.

%% file: body/appendix.tex
\section{Motivation Experiment Setup}
\label{sec:motivation-setup}

\begin{figure}[t]
\centering
\includegraphics{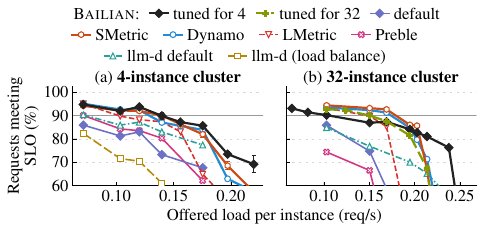}
\par
\includegraphics{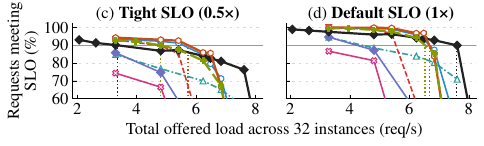}
\captionsetup{belowskip=-6pt}
\caption{\small{%
SLO attainment on an agent trace for different policies on prefill-only instances:
(a, b)~under different scales (4 vs.\ 32 instances) with the tight SLO; and
(c, d)~under different SLOs on 32 instances.
}}
\label{fig:routing-scale-and-slo-po-full}
\end{figure}

\begin{figure}[t]
\centering
\includegraphics{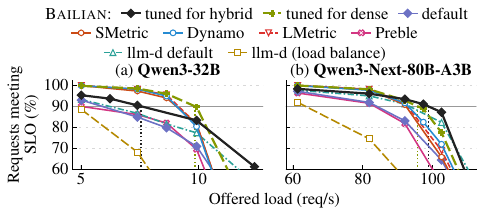}
\captionsetup{belowskip=-6pt}
\caption{\small{%
SLO attainment of scheduling policies under different models: Qwen3-32B (dense)
and Qwen3-Next-80B-A3B (hybrid) on 8 prefill-only instances replaying a chatbot trace.
}}
\label{fig:routing-policy-cost-by-model-po-full}
\end{figure}

\begin{figure}[t]
\centering
\includegraphics{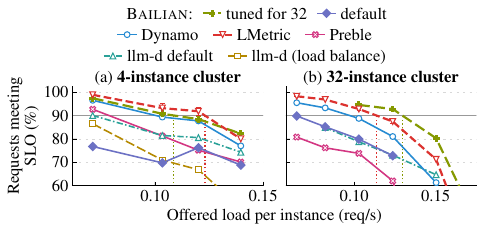}
\par
\includegraphics{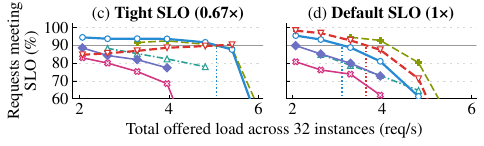}
\captionsetup{belowskip=-6pt}
\caption{\small{%
SLO attainment on an agent trace for different policies on PD-colocated instances:
(a, b)~under different scales (4 vs.\ 32 instances) with the default SLO; and
(c, d)~under different SLOs on 32 instances.
}}
\label{fig:routing-scale-and-slo-pd}
\end{figure}

\begin{figure}[t]
\centering
\includegraphics{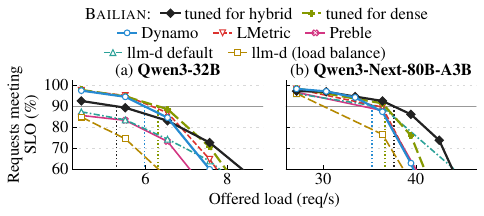}
\captionsetup{belowskip=-6pt}
\caption{\small{%
SLO attainment of scheduling policies under different models: Qwen3-32B (dense)
and Qwen3-Next-80B-A3B (hybrid) on 8 PD-colocated instances replaying a chatbot trace.
}}
\label{fig:routing-policy-cost-by-model-pd}
\end{figure}

\nospacestitle{Testbed and workloads.\,}
Each instance is one vLLM 0.19.1 engine on one H20-3e GPU with prefix caching, and all
policies run in the same llm-d~\cite{llmd2025} v1.0.0 router.
The scale and SLO experiments replay an agent trace on Qwen3-30B-A3B (MoE); the model
experiments replay a chatbot trace on Qwen3-32B (dense) and Qwen3-Next-80B-A3B in FP8
(hybrid).
Each run replays a 30-minute trace window whose first 10 minutes only warm the cache,
and takes about 34 minutes including drain and reset;
we vary the load by sampling whole sessions.
{\fig{fig:routing-scale-and-slo-po-full}} and {\fig{fig:routing-policy-cost-by-model-po-full}}
show every policy and load of {\mainfig{fig:routing-scale-and-slo}} and
{\mainfig{fig:routing-policy-cost-by-model}};
{\fig{fig:routing-scale-and-slo-pd}} and {\fig{fig:routing-policy-cost-by-model-pd}}
repeat both experiments on PD-colocated instances, which run both prefill and decode.

\stitle{SLOs.\,}
A request with an $L$-token prompt meets the SLO if its TTFT is at most $b + L/r$.
The default SLO sets $b = 0.8$\,s on prefill-only and $b = 0.6$\,s on PD-colocated
instances, with $r$ proportional to the model's prefill speed ($2{,}040$ and
$2{,}700$ tokens/s for MoE); on PD-colocated instances, it also bounds TPOT.
The tight SLO sets $b = 0.4$\,s and $r = 4{,}100$ tokens/s, without a TPOT bound.

\stitle{Compared policies.\,}
llm-d (load balance) uses round robin; llm-d default scores instances by a weighted sum
of queue length, KVCache utilization, and prefix match.
Dynamo routes a request to the instance with the fewest uncached prompt tokens left to
prefill, including its own (the prefill term of Dynamo's router
cost~\cite{ai-Dynamo}); LMetric~\cite{zhang2026lmetric} multiplies this token count by
the instance's number of requests.
Preble~\cite{srivatsa2025preble} (AIBrix's implementation~\cite{shan2025aibrix}) sends a
request whose cached prefix covers over half of its prompt to the least-loaded instance
holding that prefix, and any other request to the least-loaded instance.
SMetric~\cite{wang2026smetric} keeps a session on the instance caching its prefix while
the estimated prefill wait there fits a TTFT budget (that of the PD-colocated default
SLO), and otherwise picks the instance with the least pending prefill work.

\stitle{{\company}'s policy.\,}
{\company} scores each instance by a weighted sum of four scheduling indicators: KVCache
preference ($w_1$) and three load indicators ($w_2$--$w_4$).
A larger $w_1$ trades load balance for KVCache reuse: requests sharing a prefix go to
the instances holding it, which saves prefill computation but concentrates load
({\mainfig{fig:prod-glm-scale-down}}).
These load indicators differ in unit: $w_2$ (load) counts requests regardless of their
length, $w_3$ counts prefill tokens, and $w_4$ (prefill batch size) counts in-flight
prefills.
{\company} default uses Chatbot1's C1 weights in
Table~\mainref{tab:prod-routing-configurations}.
We tune {\company}'s policy from the deployed weights, changing one weight at a time, and
label each tuned configuration by the setting it was tuned for.

\section{Production Scheduling Configurations}
\label{sec:production-configurations}

\noindent
Table~\ref{tab:prod-routing-configurations-all} lists all 44 distinct scheduling
configurations across the seven applications covered by our production snapshot,
including the configurations in Table~\mainref{tab:prod-routing-configurations}.
Unlike the main table, each row groups all clusters with the same policy and
weights and reports their minimum--maximum size range.

\begin{table*}[t]
\vspace*{6pt}
\centering
\small
\captionsetup{skip=3pt}
\caption{Diverse policies observed in the wild for seven applications on one serving day.
$P_1$--$P_4$ denote different policies, and $w_1$--$w_4$ are their weights as defined in
Table~\mainref{tab:prod-routing-configurations}.
Size shows the minimum--maximum instance count among clusters with that configuration,
normalized to the largest cluster within the same application.
A question mark denotes an unrecorded weight value.}
\label{tab:prod-routing-configurations-all}
\setlength{\tabcolsep}{1.8pt}
\renewcommand{\arraystretch}{1.08}
\newlength{\appendixclustersizewidth}
\setlength{\appendixclustersizewidth}{2.7em}
\newlength{\clustersizeminimum}
\newlength{\clustersizespan}
\newcommand{\clustersizerange}[2]{%
    \setlength{\clustersizeminimum}{#1\appendixclustersizewidth}%
    \setlength{\clustersizespan}{#2\appendixclustersizewidth}%
    \addtolength{\clustersizespan}{-\clustersizeminimum}%
    \makebox[\appendixclustersizewidth][l]{%
        \textcolor{black!55}{\rule{\clustersizeminimum}{0.7ex}}%
        \textcolor{black!25}{\rule{\clustersizespan}{0.7ex}}}}
\input{data/prod-routing-configurations-appendix}
\begin{minipage}[t]{0.48\textwidth}
\vspace{0pt}
\begin{tabular*}{\linewidth}{@{\extracolsep{\fill}}l l c l c@{}}
\toprule
App & Policy & Config. & \multicolumn{1}{c}{Size} & Weights \\
\midrule
\routingappendixleftrows
\bottomrule
\end{tabular*}
\end{minipage}\hfill
\begin{minipage}[t]{0.48\textwidth}
\vspace{0pt}
\begin{tabular*}{\linewidth}{@{\extracolsep{\fill}}l l c l c@{}}
\toprule
App & Policy & Config. & \multicolumn{1}{c}{Size} & Weights \\
\midrule
\routingappendixrightrows
\bottomrule
\end{tabular*}
\end{minipage}
\end{table*}

\section{vLLM Updates in \mainfig{fig:engine-adaptation-timeline}}
\label{sec:engine-adaptation}

\noindent
Table~\ref{tab:engine-adaptation} lists the seven vLLM updates evaluated in
{\mainfig{fig:engine-adaptation-timeline}} (\textsection{\mainref{sec:design-adaptation}}) and the
mean TTFT error when the simulator omits (\emph{Engine updated}) or includes
(\emph{Recalibrated}) each change.

\begin{table}[t]
    \centering
    \small
    \captionsetup{position=top,belowskip=0pt,skip=3pt}
    \caption{vLLM changes in {\mainfig{fig:engine-adaptation-timeline}} and the absolute error
    in mean TTFT when the simulator omits or includes each change.}
    \label{tab:engine-adaptation}
    \input{data/engine-adaptation.tex}
\end{table}

\section{Agent-Developed Policies}
\label{sec:discuss}

\noindent
Algorithms~\ref{alg:agent-policy-a}--\ref{alg:agent-policy-c-astra} show the policies that
coding agents developed in {\sys}, as changes to {\company}'s policy with {\sys}'s tuned
weights.
We ran the agents on GPT-6 Astra~\cite{openai2026gpt6astra} and
Qwen4-Max~\cite{alibaba2026qwen4max}, both with xhigh reasoning effort, and call them Astra
and Qwen4 below.
Gray lines are this base policy, where \pcfn{Prefix}$(r, i)$ is the fraction of request
$r$'s prompt cached on instance $i$ and \pcfn{BaseScore} is {\company}'s production scoring.
Shaded lines (\pcaddkey) are the agent's changes, tagged by the change they implement.

\begin{algorithm}[!t]
\begin{pcode}
\pcl{\pckw{Input:} request $r$ with $n$ tokens, current time $t$, instance set $I$}
\pcl{\pckw{foreach} instance $i \in I$ \pckw{do}}
\pcl[1]{$\mathrm{hit}_i \gets \pcfn{Prefix}(r, i)$}
\pcl[1]{$q_i \gets$ queued requests on $i$, read from a snapshot}
\pca[1]{$S_i \gets \pcfn{PrefillTime}(n, \mathrm{hit}_i)$ \quad\pccm{$r$'s own prefill time on $i$}\pctag{1}}
\pca[1]{$\mathrm{wait}_i \gets \max(\mathrm{free}_i - t,\, 0)$ \quad\pccm{$r$'s wait on $i$}}
\pca[1]{$P_i \gets$ requests sent to $i$ after the snapshot\pctag{2}}
\pcl[1]{$s_i \gets \pcfn{BaseScore}(r, i, \mathrm{hit}_i;\, w_1, w_2, w_3, w_4)$}
\pca[1]{$s_i \gets s_i - 16 \cdot (\mathrm{wait}_i + S_i) / 50\,\mathrm{ms}$\pctag{1}}
\pca[1]{$s_i \gets s_i - 4\,q_i - 16\,P_i$\pctag{2}}
\pcl{Sample $i^*$ from the top-$k$ instances with probability $\propto 2^{s_i}$}
\pca{$\mathrm{free}_{i^*} \gets \max(\mathrm{free}_{i^*}, t) + S_{i^*}$
    \quad\pccm{queue $r$ on $i^*$}\pctag{1}}
\end{pcode}
\caption{\small{%
    Astra-developed policy on {\modela}.
    $\mathrm{free}_i$ is $i$'s virtual finish time, with prefills run one at a time
    (line~12), and \pcfn{PrefillTime} estimates prefill time from $r$'s uncached tokens.
}}
\label{alg:agent-policy-a}
\end{algorithm}

\stitle{Agent-developed policy on {\modela}.\,}
{\alg{alg:agent-policy-a}} shows the policy that Astra developed for {\modela} in Case~4
(\textsection{\mainref{sec:eval-improve}}).
Starting from {\sys}'s tuned weights, the policy makes two changes:
(1)~\emph{time-based load}: the router maintains a local virtual finish time for each
instance and penalizes its score by the estimated queuing delay plus the request's prefill
duration (estimated from its uncached tokens); and
(2)~\emph{fresher request counts}: it further penalizes instances by their snapshot queue
length and by subsequent dispatches not yet reflected in the snapshot.

\begin{algorithm}[!t]
\begin{pcode}
\pcl{\pckw{Input:} request $r$, current time $t$, instance set $I$}
\pca{\pckw{foreach} instance $i$ whose reported load decreased \pckw{do}\pctag{2}}
\pca[1]{$D_i \gets t$;\quad $m_i \gets$ prompt tokens of the request that finished}
\pcl{\pckw{foreach} instance $i \in I$ \pckw{do}}
\pcl[1]{$\mathrm{hit}_i \gets \pcfn{Prefix}(r, i)$}
\pca[1]{$j \gets i$'s pod mate\pctag{1}}
\pca[1]{$\mathrm{hit}_i \gets \max\big(\mathrm{hit}_i,\, 0.95 \cdot \pcfn{Prefix}(r, j)\big)$}
\pcl[1]{$s_i \gets \pcfn{BaseScore}(r, i, \mathrm{hit}_i;\, w_1, w_2, w_3, w_4)$}
\pca[1]{$W_i \gets 0.1\,\mathrm{s} + 0.02\,\mathrm{s} \cdot m_i / 1{,}000$
    \quad\pccm{KV-send time}\pctag{2}}
\pca[1]{\pckw{if} $t - D_i < W_i$ \pckw{then}}
\pca[2]{$s_i \gets s_i - 8\,\big(1 - (t - D_i) / W_i\big) \cdot (1 - \mathrm{hit}_i)$}
\pcl{Sample $i^*$ from the top-$k$ instances with probability $\propto 2^{s_i}$}
\end{pcode}
\caption{\small{%
    Qwen4-developed policy on {\modelc}.
    $i$'s pod mate is the other instance in its pod, on the same host, and $W_i$ estimates how long
    $i$ keeps sending the finished request's KVCache.
}}
\label{alg:agent-policy-c-qwen4}
\end{algorithm}

\begin{algorithm}[!htbp]
\begin{pcode}
\pcl{\pckw{Input:} request $r$ with $n$ tokens, current time $t$, instance set $I$}
\pca{\pckw{foreach} instance $i$ newly observed idle \pckw{do} $D_i \gets t$\pctag{3}}
\pcl{\pckw{foreach} instance $i \in I$ \pckw{do}}
\pcl[1]{$\mathrm{hit}_i \gets \pcfn{Prefix}(r, i)$}
\pcl[1]{$s_i \gets \pcfn{BaseScore}(r, i, \mathrm{hit}_i;\, w_1, w_2, w_3, w_4)$}
\pca[1]{\pckw{if} $n \le 2050$ \pckw{then}
    \quad\pccm{no prefix bonus for short requests}\pctag{1}}
\pca[2]{$s_i \gets s_i - 24\,\mathrm{hit}_i$}
\pca[1]{$j \gets i$'s pod mate\quad\pccm{pod-mate prefix affinity}\pctag{2}}
\pca[1]{$s_i \gets s_i + 20\,\max(0,\, \pcfn{Prefix}(r, j) - \mathrm{hit}_i)$}
\pca[1]{\pckw{if} $i$ is idle \pckw{then}
    \quad\pccm{KV-send cooldown}\pctag{3}}
\pca[2]{$s_i \gets s_i - 6\,\pcfn{RemainingKV}(L_i, t - D_i) / 0.2\,\mathrm{s}$}
\pcl{Sample $i^*$ from the top-$k$ instances with probability $\propto 2^{s_i}$}
\pca{$L_{i^*} \gets n$\pctag{3}}
\end{pcode}
\caption{\small{%
    Astra-developed policy on {\modelc}.
    $L_i$ is the prompt length of the last request sent to $i$ (line~13), and
    \pcfn{RemainingKV} estimates its KV-send time left $t - D_i$ after $i$ turns idle,
    from a precomputed table.
}}
\label{alg:agent-policy-c-astra}
\end{algorithm}

\begin{figure}[t]
    \centering
    \includegraphics[width=\columnwidth]{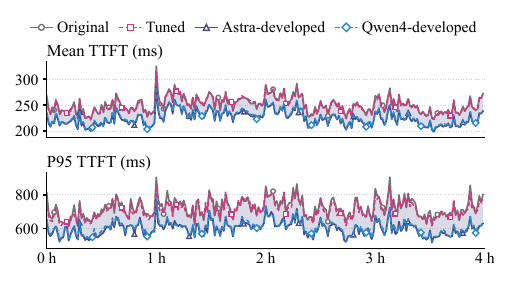}
    \captionsetup{belowskip=7pt}
    \caption{\small{%
    Simulated mean and P95 TTFT on {\modelc} over a 4-hour window under the original
    policy, the {\sys}-tuned policy, and the policies developed by Qwen4 and Astra.
    }}
    \label{fig:qwen-flash-rsi-independent-4h}
\end{figure}

\stitle{Agent-developed policies on {\modelc}.\,}
On {\modelc}, we separately used Qwen4 ({\alg{alg:agent-policy-c-qwen4}}) and Astra
({\alg{alg:agent-policy-c-astra}}) for policy development.
The two agents made similar changes over {\sys}'s tuned policy and achieved comparable
improvements in a 4-hour offline simulation ({\fig{fig:qwen-flash-rsi-independent-4h}}),
reducing mean and P95 TTFT by 9.4\% and 15.2\% for Qwen4 and by 10.1\% and 15.8\%
for Astra, respectively.
The Qwen4-developed policy ({\alg{alg:agent-policy-c-qwen4}}) makes two changes:
(1)~\emph{pod-mate prefix affinity}: the two instances in a pod run on the same host, so an
instance can read its pod mate's cached prefix faster than a remote read; the policy
credits each instance with $95\%$ of its pod mate's prefix match, when larger than its own,
to exploit KVCache reuse across pod mates;
and
(2)~\emph{KV-send cooldown}: reported prefill load may drop before KV sending finishes;
the router detects this drop and temporarily penalizes the instance, preventing the transfer
from delaying a new request's execution and KVCache load (the penalty decays over time and
is reduced for requests with strong prefix affinity).
The Astra-developed policy ({\alg{alg:agent-policy-c-astra}}) makes three changes, the
last two sharing these ideas in different forms:
(1)~\emph{no prefix bonus for short requests}: it removes the prefix bonus for requests of
at most 2,050 tokens;
(2)~\emph{pod-mate prefix affinity}: it rewards the part of the prefix that only the pod
mate caches; and
(3)~\emph{KV-send cooldown}: it penalizes an idle instance by the KV-send time left for the
last request sent to it.

%% file: data/prod-routing-configurations-appendix.tex
\newcommand{\routingappendixleftrows}{%
\multirow[t]{6}{*}{Chatbot1} & \multirow{3}{*}{$P_{1}: (w_1,w_2)$} & K1 & \clustersizerange{0.25}{0.625} & $(10,20)$ \\
 &  & K2 & \clustersizerange{0.125}{0.125} & $(10,50)$ \\
 &  & K6 & \clustersizerange{0.125}{0.25} & $(0,50)$ \\
\cmidrule(l){2-5}
 & \multirow{2}{*}{$P_{2}: (w_1,w_2,w_3)$} & K3 & \clustersizerange{0.125}{1} & $(10,10,50)$ \\
 &  & K5 & \clustersizerange{0.125}{0.25} & $(0,0,20)$ \\
\cmidrule(l){2-5}
 & \multirow{1}{*}{$P_{3}: (w_1,w_2,w_4)$} & K4 & \clustersizerange{0.125}{0.125} & $(50,25,30)$ \\
\midrule
\multirow[t]{15}{*}{Chatbot2} & \multirow{10}{*}{$P_{1}: (w_1,w_2)$} & K1 & \clustersizerange{0.006666666667}{0.006666666667} & $(0,0)$ \\
 &  & K3 & \clustersizerange{0.003333333333}{0.006666666667} & $(0,20)$ \\
 &  & K4 & \clustersizerange{0.003333333333}{0.003333333333} & $(0,50)$ \\
 &  & K5 & \clustersizerange{0.006666666667}{0.006666666667} & $(1,20)$ \\
 &  & K6 & \clustersizerange{0.006666666667}{0.006666666667} & $(1,50)$ \\
 &  & K7 & \clustersizerange{0.003333333333}{0.2566666667} & $(10,20)$ \\
 &  & K9 & \clustersizerange{0.003333333333}{0.02333333333} & $(20,20)$ \\
 &  & K10 & \clustersizerange{0.003333333333}{0.1266666667} & $(20,1000)$ \\
 &  & K12 & \clustersizerange{0.003333333333}{0.006666666667} & $(30,10)$ \\
 &  & K15 & \clustersizerange{0.14}{0.1933333333} & $(50,25)$ \\
\cmidrule(l){2-5}
 & \multirow{4}{*}{$P_{2}: (w_1,w_2,w_3)$} & K2 & \clustersizerange{0.006666666667}{0.63} & $(0,0,10)$ \\
 &  & K8 & \clustersizerange{0.02}{0.02} & $(20,0,10)$ \\
 &  & K13 & \clustersizerange{0.003333333333}{0.13} & $(30,10,20)$ \\
 &  & K14 & \clustersizerange{0.003333333333}{1} & $(30,10,30)$ \\
\cmidrule(l){2-5}
 & \multirow{1}{*}{$P_{4}: (w_1,w_2,w_3,w_4)$} & K11 & \clustersizerange{0.003333333333}{0.06666666667} & $(30,0,20,30)$ \\
}
\newcommand{\routingappendixrightrows}{%
\multirow[t]{6}{*}{Chatbot3} & \multirow{6}{*}{$P_{1}: (w_1,w_2)$} & K1 & \clustersizerange{0.02222222222}{0.6444444444} & $(10,20)$ \\
 &  & K2 & \clustersizerange{0.02222222222}{1} & $(10,50)$ \\
 &  & K3 & \clustersizerange{0.04444444444}{0.2222222222} & $(20,?)$ \\
 &  & K4 & \clustersizerange{0.02222222222}{0.2666666667} & $(20,20)$ \\
 &  & K5 & \clustersizerange{0.02222222222}{0.2222222222} & $(20,1000)$ \\
 &  & K6 & \clustersizerange{0.04444444444}{0.04444444444} & $(30,10)$ \\
\midrule
\multirow[t]{5}{*}{Agent1} & \multirow{2}{*}{$P_{2}: (w_1,w_2,w_3)$} & K1 & \clustersizerange{0.02}{1} & $(80,10,20)$ \\
 &  & K2 & \clustersizerange{0.05}{0.34} & $(80,10,30)$ \\
\cmidrule(l){2-5}
 & \multirow{3}{*}{$P_{4}: (w_1,w_2,w_3,w_4)$} & K3 & \clustersizerange{0.04}{0.48} & $(30,0,20,30)$ \\
 &  & K4 & \clustersizerange{0.46}{0.46} & $(50,10,30,20)$ \\
 &  & K5 & \clustersizerange{0.38}{0.38} & $(15,0,30,10)$ \\
\midrule
\multirow[t]{2}{*}{Agent2} & \multirow{2}{*}{$P_{4}: (w_1,w_2,w_3,w_4)$} & K1 & \clustersizerange{0.1612903226}{1} & $(30,10,20,20)$ \\
 &  & K2 & \clustersizerange{0.5537634409}{0.9247311828} & $(50,10,20,20)$ \\
\midrule
\multirow[t]{5}{*}{Agent3} & \multirow{2}{*}{$P_{1}: (w_1,w_2)$} & K3 & \clustersizerange{0.001666666667}{0.4733333333} & $(50,25)$ \\
 &  & K5 & \clustersizerange{0.006666666667}{0.01} & $(80,25)$ \\
\cmidrule(l){2-5}
 & \multirow{3}{*}{$P_{2}: (w_1,w_2,w_3)$} & K1 & \clustersizerange{0.3333333333}{1} & $(30,10,30)$ \\
 &  & K2 & \clustersizerange{0.003333333333}{0.03166666667} & $(30,20,30)$ \\
 &  & K4 & \clustersizerange{0.003333333333}{0.003333333333} & $(50,25,30)$ \\
\midrule
\multirow[t]{5}{*}{Agent4} & \multirow{1}{*}{$P_{1}: (w_1,w_2)$} & K4 & \clustersizerange{0.002881844380}{0.002881844380} & $(50,25)$ \\
\cmidrule(l){2-5}
 & \multirow{1}{*}{$P_{2}: (w_1,w_2,w_3)$} & K2 & \clustersizerange{0.002881844380}{0.002881844380} & $(30,20,30)$ \\
\cmidrule(l){2-5}
 & \multirow{1}{*}{$P_{3}: (w_1,w_2,w_4)$} & K5 & \clustersizerange{0.005763688761}{0.005763688761} & $(50,25,30)$ \\
\cmidrule(l){2-5}
 & \multirow{2}{*}{$P_{4}: (w_1,w_2,w_3,w_4)$} & K1 & \clustersizerange{0.002881844380}{0.09510086455} & $(30,10,20,30)$ \\
 &  & K3 & \clustersizerange{0.002881844380}{1} & $(30,25,20,30)$ \\
}

%% file: data/engine-adaptation.tex
\begingroup
\small
\renewcommand{\arraystretch}{1.0}
\setlength{\aboverulesep}{0.3ex}
\setlength{\belowrulesep}{0.4ex}
\def\monthday#1-#2-#3\relax{#2/#3}
\begin{filecontents*}{data/engine-adaptation.csv}
merge_date,omitted_error_pct,incorporated_error_pct,change,pr,pre_update_error_pct
2026-09-17,8.932045494756357,0.45981739471758765,Cap running requests per instance,56758,0.21769976353724907
2026-09-22,37.54797517997075,0.457923239886604,Lift prefill cap for a lone request,57951,0.45981739471758765
2026-09-23,53.001402144631335,3.7346326375697347,Skip non-local expert slots in Triton MoE,58051,0.9090426854974187
2026-09-24,60.41410036119292,1.1458484576264194,Scale prefill cap with request count,58459,0.457923239886604
2026-09-24,64.49900691152328,3.3308024520655177,Select matmul parameters at graph capture,57586,
2026-09-29,66.9493762161031,0.012662829119902685,Prioritize waiting requests with allocated KVCache blocks,58947,0.3390636224521293
2026-10-03,23.75919195890468,3.8737522756447706,Tune MoE weighted-sum launch parameters,59731,14.11869128535368
\end{filecontents*}
\csvreader[
  respect underscore,
  tabular={@{}l@{\hspace{4pt}}p{12.5em}@{\hspace{5pt}}r@{\,}c@{\,}l@{}},
  table head={\toprule\multicolumn{2}{@{}c}{vLLM change} &
    \multicolumn{3}{@{}c@{}}{Mean TTFT error (\%)}\\
    \cmidrule(r){1-2}\cmidrule{3-5}Merged & Description & Omitted & $\to$ &
    Included\\\midrule},
  table foot=\bottomrule
]{data/engine-adaptation.csv}{}{%
  \expandafter\monthday\csvcoli\relax & \raggedright\csvcoliv~\cite{vllmPR\csvcolv} &
  \pgfmathprintnumber[fixed,fixed zerofill,precision=1]{\csvcolii} & &
  \pgfmathprintnumber[fixed,fixed zerofill,precision=2]{\csvcoliii}%
}
\endgroup